\documentclass[trackchanges]{aastex701}

\begin{document}

\title{A LOFAR/EuroFlash View of the 41-s PSR J0311+1402}


\author[orcid=0009-0003-5650-796X,gname=Dirk,sname=Kuiper]{Dirk Kuiper}
\affiliation{Anton Pannekoek Institute for Astronomy, University of Amsterdam, Science Park 904, 1098 XH Amsterdam, The Netherlands}
\email[show]{d.kuiper@uva.nl}

\author[orcid=0000-0001-8057-0633,gname=Reshma,sname=Anna-Thomas]{Reshma Anna-Thomas}
\affiliation{ASTRON, Netherlands Institute for Radio Astronomy, Oude Hoogeveensedijk 4, 7991 PD Dwingeloo, The Netherlands}
\affiliation{Anton Pannekoek Institute for Astronomy, University of Amsterdam, Science Park 904, 1098 XH Amsterdam, The Netherlands}
\email{thomas@astron.nl}

\author[orcid=0000-0002-1429-9010,gname=Cees,sname=Bassa]{Cees Bassa}
\affiliation{ASTRON, Netherlands Institute for Radio Astronomy, Oude Hoogeveensedijk 4, 7991 PD Dwingeloo, The Netherlands}
\email{bassa@astron.nl}

\author[orcid=0009-0002-4406-7330,gname=Ruby,sname=Duncan]{Ruby Duncan}
\affiliation{Anton Pannekoek Institute for Astronomy, University of Amsterdam, Science Park 904, 1098 XH Amsterdam, The Netherlands}
\email{r.a.duncan@uva.nl}

\author[orcid=0000-0002-5025-4645,gname=Alexa,sname=Gordon]{Alexa Gordon}
\altaffiliation{Brinson Prize Fellow}
\affiliation{Division of Physics, Mathematics and Astronomy, California Institute of Technology, 1200 East California Boulevard, Pasadena, CA 91125, USA}
\email{agordon@caltech.edu}

\author[orcid=0000-0003-2317-1446,gname=Jason,sname=Hessels]{Jason Hessels}
\affiliation{Trottier Space Institute, McGill University, 3550 rue University, Montr\'eal, QC H3A 2A7, Canada}
\affiliation{Department of Physics, McGill University, 3600 rue University, Montr\'eal, QC H3A 2T8, Canada}
\affiliation{Anton Pannekoek Institute for Astronomy, University of Amsterdam, Science Park 904, NL-1098 XH Amsterdam, The Netherlands}
\affiliation{ASTRON, Netherlands Institute for Radio Astronomy, Oude Hoogeveensedijk 4, 7991 PD Dwingeloo, The Netherlands}
\email{hessels@physics.mcgill.ca}

\author[orcid=0000-0001-8061-3760,gname=Vishambhar Nath,sname=Pandey]{Vishambhar Nath Pandey}
\affiliation{ASTRON, Netherlands Institute for Radio Astronomy, Oude Hoogeveensedijk 4, 7991 PD Dwingeloo, The Netherlands}
\email{pandey@astron.nl}

\author[orcid=0000-0002-4357-8027,gname=Inés,sname=Pastor-Marazuela]{Inés Pastor-Marazuela}
\affiliation{ASTRON, Netherlands Institute for Radio Astronomy, Oude Hoogeveensedijk 4, 7991 PD Dwingeloo, The Netherlands}
\affiliation{Anton Pannekoek Institute for Astronomy, University of Amsterdam, Science Park 904, 1098 XH Amsterdam, The Netherlands}
\email{pastor@astron.nl}

\author[orcid=0000-0002-4795-697X,gname=Ziggy,sname=Pleunis]{Ziggy Pleunis}
\affiliation{Anton Pannekoek Institute for Astronomy, University of Amsterdam, Science Park 904, NL-1098 XH Amsterdam, The Netherlands}
\affiliation{ASTRON, Netherlands Institute for Radio Astronomy, Oude Hoogeveensedijk 4, 7991 PD Dwingeloo, The Netherlands}
\email{z.pleunis@uva.nl}

\author[orcid=0009-0004-1397-9331,gname=Sylvain,sname=Ranguin]{Sylvain Ranguin}
\affiliation{Anton Pannekoek Institute for Astronomy, University of Amsterdam, Science Park 904, 1098 XH Amsterdam, The Netherlands}
\email{s.l.ranguin@uva.nl}

\author[orcid=0000-0002-1195-7022,gname=Antonia,sname=Rowlinson]{Antonia Rowlinson}
\affiliation{Anton Pannekoek Institute for Astronomy, University of Amsterdam, Science Park 904, 1098 XH Amsterdam, The Netherlands}
\affiliation{ASTRON, Netherlands Institute for Radio Astronomy, Oude Hoogeveensedijk 4, 7991 PD Dwingeloo, The Netherlands}
\email{b.a.rowlinson@uva.nl}

\author[orcid=0000-0002-6823-2073,gname=Kaitlyn,sname=Shin]{Kaitlyn Shin}
\affiliation{Division of Physics, Mathematics and Astronomy, California Institute of Technology, 1200 East California Boulevard, Pasadena, CA 91125, USA}
\email{kaitshin@caltech.edu}

\author[orcid=0000-0002-4940-5610,gname=Lars,sname=Zwaan]{Lars Zwaan}
\affiliation{Anton Pannekoek Institute for Astronomy, University of Amsterdam, Science Park 904, 1098 XH Amsterdam, The Netherlands}
\affiliation{ASTRON, Netherlands Institute for Radio Astronomy, Oude Hoogeveensedijk 4, 7991 PD Dwingeloo, The Netherlands}
\email{l.p.zwaan@uva.nl}

\begin{abstract}
Nearby, slow pulsars probe both the local interstellar medium and neutron stars at their lowest spin-down luminosities, where radio emission should cease and the surface should have cooled. We detected the 41-s pulsar PSR J0311+1402 in an untargeted search of archival LOFAR time-domain data from 2017, and then in archival LOFAR imaging data from 2017 to 2023, together covering 119--187\,MHz. Its 8-ms sub-pulses give a dispersion measure (DM) of $1.402\pm0.004$\,pc\,cm$^{-3}$, the lowest of any known radio pulsar. The NE2025 electron-density model places the pulsar at 124\,pc, inside the Local Bubble, making it likely the nearest known radio pulsar. Long-baseline imaging at multiple epochs constrains the position to 0.07\arcsec\ and reveals a proper motion of $106\pm3$\,mas\,yr$^{-1}$. Pulsar timing results in a period derivative of $(7.63\pm0.41)\times10^{-15}$\,s\,s$^{-1}$. The implied spin-down luminosity, $4.3\times10^{27}$\,erg\,s$^{-1}$, 4.7 times below that of any other radio pulsar, places it beyond the death lines, but it still appears to emit like an ordinary pulsar. It nulls in at most 6\% of rotations, is on average 34--42\% linearly polarized, and has a duty cycle (1.1\%) and sub-pulse spacing (80\,ms) within a factor of about two of those expected at its period from the scalings for faster, non-recycled pulsars. The rotation measure, $+1.5\pm0.1$\,rad\,m$^{-2}$, implies a line-of-sight magnetic field of $+1.3\,\mu$G, about half that expected from local-field measurements, and the scintillation implies 20--40 times more scattering than NE2025 predicts. \textit{Swift} XRT and Keck/LRIS observations limit the neutron star's surface temperature to $T_\infty < 1.4\times10^5$\,K at 124\,pc. This finding exemplifies how searches that discard the lowest DMs miss such pulsars, and if PSR J0311+1402 is typical, the Galaxy might hold on the order of $10^5$--$10^6$ of them.
\end{abstract}



\section{Introduction}

As a radio pulsar spins down, the voltage that its rotation can drive across the polar cap decreases. Below a minimum spin-down power, this voltage can no longer sustain the pair production on which the radio emission is thought to depend \citep{Chen1993,Zhang2000}. This defines a model-dependent ``death line'' in the diagram of period against period derivative, beyond which radio pulses should cease to be visible. In the past few years, however, radio sources with periods of minutes to hours have been found, now called long-period radio transients \citep{HurleyWalker2022,HurleyWalker2023}. If these were isolated neutron stars, they would lie far beyond the death line, but at least some are white-dwarf binaries \citep{deRuiter2025} and the nature of the others is still debated \citep[see][for a review]{Rea2026}. Among radio pulsars, the 8.5-s PSR J2144$-$3933 already lies beyond the simplest death lines \citep{Young1999}, and slower ones have since been found: PSR J0250+5854, with a period of 23.5\,s, in the LOFAR Tied-Array All-Sky Survey \citep[LOTAAS;][]{Sanidas2019,Tan2018}, and PSR J0901$-$4046, with 76\,s \citep{Caleb2022}. Their spin-down luminosities, (2--8)$\times10^{28}$\,erg\,s$^{-1}$, are among the lowest of any radio pulsar \citep[ATNF catalog v2.9.0;][]{Manchester2005}, and all three challenge models of the radio emission \citep{Young1999,Tan2018,Caleb2022}.

Their characteristic ages, $P/2\dot P$ assuming magnetic dipole braking, range from 5 to 270\,Myr, and their dipole magnetic fields, inferred from $P$ and $\dot P$, from $2\times10^{12}$ to $1\times10^{14}$\,G. Thermal emission could show whether these neutron stars are as cold as their ages imply, or are heated, for example by the decay of their magnetic fields. Without internal heating, a neutron star is expected to cool to $\sim10^3$\,K by $\sim20$\,Myr \citep{Yakovlev2004}. Far-ultraviolet observations with the \textit{Hubble Space Telescope} (\textit{HST}) have measured or limited the surface temperatures of three old pulsars within 300\,pc, two of which have ordinary periods. PSR B0950+08, with a period of 0.25\,s, is 17.5\,Myr old and at 260\,pc, and has a surface temperature of $(6$--$12)\times10^4$\,K \citep{Pavlov2017,Abramkin2022}, which these authors attribute to heating at late times. For PSR J0108$-$1431, with 0.81\,s and at 210\,pc, a tentative detection limits the temperature to below $5.9\times10^4$\,K \citep{Abramkin2021}, and the 8.5-s PSR J2144$-$3933, at 160\,pc, is colder than $4.2\times10^4$\,K \citep{Guillot2019}. The two slower pulsars are farther away: PSRs J0901$-$4046 and J0250+5854 are at about 0.3--0.5 and 1.6\,kpc, and neither has been detected outside the radio band \citep{Tan2018,Caleb2022,Tan2023}. At these distances the limits are far less constraining: deep X-ray observations of PSR J0250+5854 still allow a surface temperature of up to $6\times10^5$\,K \citep{Tan2023}, several times that of the nearby old pulsars. So far, the only radio pulsar that is both this slow and close enough for such measurements is PSR J2144$-$3933.

Proximity is also important because the signal of a nearby pulsar crosses only the local interstellar medium. Its dispersion measure (DM) then measures the column of free electrons in that medium; its rotation measure (RM), divided by the DM, gives the mean magnetic field along the line of sight; and its scattering, which broadens the pulses and makes them scintillate, probes fluctuations in the electron density (e.g. driven by turbulence). The Sun lies inside the Local Bubble, a cavity of hot ($\sim10^6$\,K), low-density ($n_e\approx4\times10^{-3}$\,cm$^{-3}$) gas bounded by a shell of denser gas and dust \citep{Snowden2014,Zucker2022,Yeung2024}. Measurements of nearby pulsars have been used to estimate the magnetic field within a few hundred parsecs of the Sun \citep{Salvati2010} and to locate scattering screens, some near the edge of the Bubble and others well inside it \citep{Ocker2024,Reardon2025}.

In LOTAAS data from 2017, as part of our untargeted reprocessing of the survey, we detected a 41-s pulsar with a DM of 1.4\,pc\,cm$^{-3}$, and we subsequently also detected it in imaging observations of the LOFAR Two-metre Sky Survey (LoTSS) from 2017 and 2023. Upon comparison with the literature we determined we had found PSR J0311+1402 independently: it had first been discovered with ASKAP and timed with MeerKAT \citep{Wang2025}, with an overestimated DM of $19.9\pm1.4$\,pc\,cm$^{-3}$, which would place it at 1.25\,kpc. With the Large Phased Array of the Pushchino Radio Astronomy Observatory, \citet{Tyulbashev2025} measured a DM of $1\pm0.5$\,pc\,cm$^{-3}$ from 35 single pulses at 111\,MHz (its precision limited by the 2.5-MHz bandwidth), which already placed it at about 100\,pc, and a period derivative of $(7.871\pm0.095)\times10^{-15}$\,s\,s$^{-1}$ from the arrival times of its pulses over ten years.

These two DMs differ by a factor of 20. Only if the lower one is correct is PSR J0311+1402 close enough for its surface temperature to be constrained, and does its signal cross only the local interstellar medium. Here we measure the DM from the sub-pulses in the LOTAAS data, and the RM and scintillation mainly from the LoTSS data. With the international LOFAR stations we measure the position and, for the first time, the proper motion. We time the pulsar with LOFAR as an independent check of the Pushchino period derivative, and use the proper motion to find how much of it is intrinsic. We find a DM of $1.402\pm0.004$\,pc\,cm$^{-3}$, which with the NE2025 electron-density model \citep{Ocker2026} places the pulsar at about 124\,pc, probably closer than any radio pulsar with a measured parallax, and a spin-down luminosity lower than that of any other radio pulsar. We also limit its surface temperature with X-ray and optical observations. Section~\ref{sec:obs} describes the observations and data reduction, Section~\ref{sec:res} presents the results, and Section~\ref{sec:disc} discusses the place of the pulsar inside the Local Bubble, its emission beyond the death line, and why such pulsars are missed.

\section{Observations and Data Reduction} \label{sec:obs}
\subsection{LOTAAS} \label{sec:lotaas}
We found PSR J0311+1402 in our untargeted reprocessing of the LOTAAS archive, which aims to improve the sensitivity of the survey to wide pulses and long periods \citep{Kuiper2026flat}. The archival data have 2-bit samples, requantized in blocks of 24.16\,s. With the stored scales and offsets of these blocks we reconstructed the dynamic spectra at 32-bit precision, which keeps the slow variations of the baseline, and averaged them from 0.49\,ms and 12.2\,kHz to 7.86\,ms and 48.8\,kHz. Each beam was then flat-fielded: divided, in every channel and time sample, by the mean of the 61 central beams of the pointing, which removes the bandpass and the variations in time that all beams share \citep{Kuiper2026flat}. Channels with persistent interference were masked, and---crucially---no zero-DM filter was applied. The data were dedispersed with a GPU implementation of Fourier-domain dedispersion \citep{Bassa2022}, at trial DMs from 0 to $10^4$\,pc\,cm$^{-3}$, in steps of 0.1\,pc\,cm$^{-3}$ below 150\,pc\,cm$^{-3}$. Each dedispersed time series was searched for single pulses with boxcar filters from one sample to 10\,min wide, and for periodic signals with a Fourier search that sums up to 16 harmonics, for periods from 16\,ms to 300\,s. The search, like all other LOFAR processing in this Letter, ran on the EuroFlash cluster \citep{Pandey2026}.

PSR J0311+1402 was observed on 2017 September 15 (MJD 58011.1) in LOTAAS \citep{Sanidas2019}, which used the six LOFAR Superterp stations \citep{vanHaarlem2013} to form tied-array beams \citep{Stappers2011} at 119--151\,MHz for one hour per pointing. The pulsar lies $0.05\arcdeg$ from the center of beam 53 of the second sub-array pointing and is also detected in three neighboring beams $0.24\arcdeg$ away. Both searches detected the pulsar. The Fourier search found the harmonics of its 40.9-s period, most significantly at a third of the period, at a DM of 1.9\,pc\,cm$^{-3}$ and with a nominal false-alarm probability of $10^{-85}$, against a detection threshold of $10^{-12}$. The single-pulse search found 20 pulses with S/N of 6--19 at DMs of 1.2--1.9\,pc\,cm$^{-3}$, all at the same rotational phase. Because the signal peaked so close to zero DM, where most interference appears, our candidate selection set it aside (Section~\ref{sec:missed}); we identified it later, when inspecting candidates with long periods.

For the analyses below we used the data at 1.97-ms and 48.8-kHz resolution, after leveling each channel by its median and robust scatter within each 24.16-s block and masking channels with persistent interference, again without a zero-DM filter. We also made a flat-fielded copy of these data, divided by the mean of 16 central beams of the pointing that do not contain the pulsar \citep{Kuiper2026flat}. For the single-pulse analyses we cut the hour into its 88 rotations, each a 3-s window centered on the pulse.

\subsection{LoTSS} \label{sec:lotss}
To follow up the detection we used LoTSS \citep{Shimwell2017,Shimwell2022}, an imaging survey at similar frequencies whose archived visibilities keep the full polarization. From these we form dynamic spectra at the position of the pulsar, to time it and to study its single pulses, polarization and scintillation, and images with the international stations, to measure its position and proper motion. The pulsar is $0.84\arcdeg$ from the center of field P048+14, which was observed for 8.1\,h on 2017 December 13 and for 2\,h each on 2023 November 29 and 30.

We retrieved these observations from the LOFAR Long Term Archive at their original resolution of 1\,s and 12.2\,kHz, together with the observations of the flux calibrators 3C\,48 (2017) and 3C\,196 (2023). We calibrated them with LINC \citep{deGasperin2019}, which derives the clock offsets, bandpass and polarization alignment from the calibrator and corrects the target field for these and for the ionospheric phases of the Dutch stations, using a sky model of the field. The international stations, which we need for the astrometry, were calibrated further as described in Section~\ref{sec:vlbi}. To measure pulse arrival times (Section~\ref{sec:timing}) we used only the Dutch stations. Keeping the 1-s resolution, we phase-shifted their cross-correlations to the position of the pulsar and formed the weighted mean, which gives a Stokes~I dynamic spectrum over 120--187\,MHz. We averaged it to 48.8\,kHz, the resolution of the LOTAAS data, which still resolves the narrowest scintles (Section~\ref{sec:prop}).

For the single-pulse, polarization, and scintillation analyses (Sections~\ref{sec:sp}, \ref{sec:pol} and \ref{sec:prop}) we also used the international stations. We applied the calibration of Section~\ref{sec:vlbi} again to the full-resolution data, in the direction of the pulsar only. With DP3 \citep{vanDiepen2018}, the data were phase-shifted to the pulsar and averaged to 48.8\,kHz, the station beam model and the delay and direction-dependent solutions were applied, and the visibilities of each group of baselines were summed for every 1-s integration and all four correlations (Appendix~\ref{app:fullarray}). Compared with the Dutch core baselines alone, this full-array beam (Dutch and international stations) has 1.4--2 times the S/N.

To extend the timing baseline, we also used nine LoTSS observations of two neighboring fields: P047+16, $2.2\arcdeg$ from the pulsar, on 2017 March 8 and 15 and 2021 January 25, and P045+14, $1.8\arcdeg$ from it, on six dates from 2021 November 1 to 2022 January 2, each 4\,h long. Their calibrated visibilities are public in LoTSS DR3 \citep{ShimwellDR3} at 8.011-s and 97.7-kHz resolution, for the Dutch stations only and averaged at the field center. For P045+14 we used a source-subtracted version at 390.6\,kHz. Because averaging at the field center smears the pulsar on long baselines, we used only baselines shorter than 6\,km, where it loses at most about 10\% of its amplitude, and formed a Stokes~I dynamic spectrum from these baselines as for the 1-s data.

\subsection{LOFAR-VLBI Calibration and Imaging} \label{sec:vlbi}
The three observations of P048+14 include 12 international stations in 2017 and on 2023 November 30 and 11 on November 29, with baselines of up to 1900\,km, or $1.2\times10^{6}$ wavelengths at the top of the band. We calibrated them with the LOFAR-VLBI pipeline PILOT \footnote{\url{https://github.com/LOFAR-VLBI/pilot}} \citep{Morabito2022}. A first self-calibration on J0318+1317, a compact source $1.2\arcdeg$ from the field center selected from the LOFAR Long-Baseline Calibrator Survey \citep{Jackson2022}, gives the delay and phase of every station. The data were then phase-shifted to 151 directions and averaged: 86 sources brighter than 25\,mJy, which we self-calibrated individually \citep{vanWeeren2021}, 40 sources with \textit{Gaia} counterparts, and the pulsar with nearby compact sources. We applied the solutions of ILTJ031059.20+140232.0, a compact source of about 50\,mJy $4.7\arcmin$ from the pulsar, to the pulsar and, without facets, to 47 sources within $40\arcmin$ of it, which serve as position references. In each observation we imaged the pulsar and each of these sources with WSClean \citep{Offringa2014} at $0.04\arcsec$ pixels with Briggs robust weighting of $-0.5$, leaving out baselines shorter than 5000 wavelengths, and fitted their positions with PyBDSF \citep{Mohan2015}. For the pulsar we used only the 1-s integrations within $\pm0.8$\,s of the pulse predicted by a preliminary timing solution, 3.9\% of the data, which raises its S/N by a factor of 2.2--3.5. An error of 1.3\arcsec\ in the position assumed by that solution moves the predicted pulse by at most 3\,ms.

\subsection{X-Ray and Optical Observations} \label{sec:xobs}
The Neil Gehrels \textit{Swift} Observatory \citep{Gehrels2004} observed the pulsar on 2025 August 19, 20 and 22 (target ID 03000027), with the X-Ray Telescope \citep[XRT;][]{Burrows2005} in photon-counting mode and the UV/Optical Telescope \citep[UVOT;][]{Roming2005} in the $U$ filter. The XRT exposure at the pulsar position is 21.1\,ks. We used the cleaned event files and exposure maps from the archive.

We imaged the field with the Low Resolution Imaging Spectrometer \citep[LRIS;][]{Oke1995} on the Keck~I telescope on 2026 November 5 UTC, in the $g$ and $R$ filters simultaneously, for 4860 and 5832\,s in total, with a 1.0\arcsec\ seeing (Program ID C426; PI Shin). The images were reduced with POTPyRI\footnote{\url{https://github.com/CIERA-Transients/POTPyRI}} (K.~Paterson et al., in prep.) and photometrically calibrated against Pan-STARRS1 \citep{Chambers2016,Flewelling2020}. At the time of the observation the pulsar was at $\alpha = 03^{\mathrm{h}}11^{\mathrm{m}}18\fs650$, $\delta = +14\arcdeg02\arcmin19\farcs74$ (International Celestial Reference System, ICRS), as predicted from our astrometry and proper motion (Section~\ref{sec:astrometry}); with the astrometric uncertainty of the images, 0.08--0.16\arcsec calibrated to Gaia DR3 \citep{GaiaDR3}, its position in the images is known to 0.2\arcsec.

\section{Results} \label{sec:res}
\subsection{Detection, Pulse Profile and Single Pulses} \label{sec:sp}
\begin{figure*}[t!]
\centering
\includegraphics[width=\textwidth]{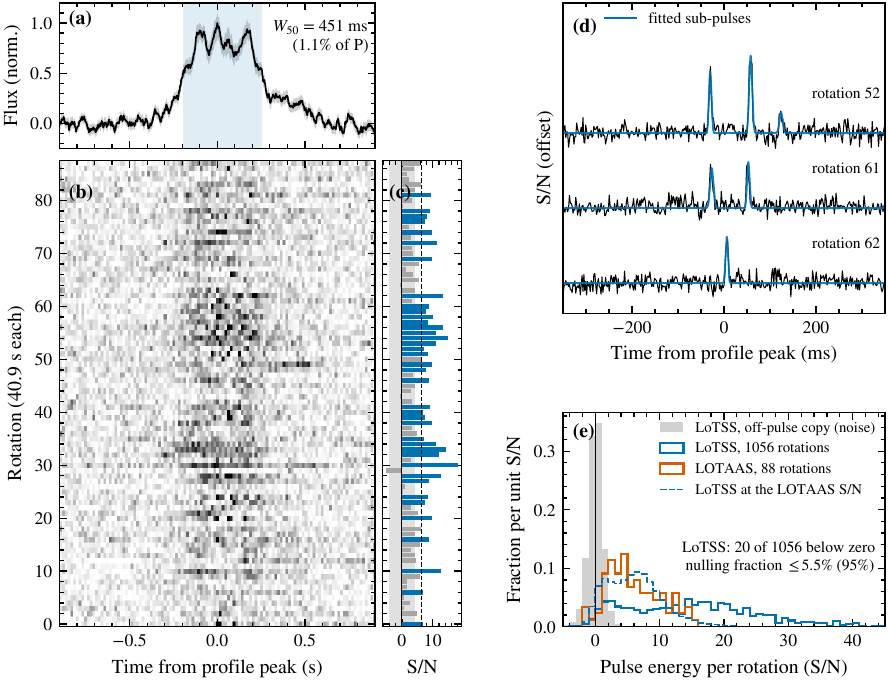}
\caption{Single pulses of PSR J0311+1402 at 119--151\,MHz (a--d: LOTAAS, 2017 September 15; DM 1.402\,pc\,cm$^{-3}$) and the pulse energies in LoTSS (e).
(a) Integrated profile of the 88 rotations, smoothed to 32\,ms, with the 16th--84th percentile range of profiles made from bootstrap resamples of the 88 rotations (gray), which shows how much the profile depends on the particular rotations observed. The shaded region marks the width at half maximum.
(b) All 88 rotations, one per row, at 16-ms resolution.
(c) S/N of each rotation in a 0.8-s window around the pulse. Blue bars are detected above $3\sigma$ (dashed line); the gray band is the $\pm2\sigma$ range of noise alone, measured away from the pulse.
(d) The three brightest pulses at 2-ms resolution (black), with the sub-pulses fitted in the dispersion-measure analysis (blue; Appendix~\ref{app:dm}).
(e) Pulse energy per rotation, in units of the noise of each observation, in the three LoTSS observations (full-array beam, 1056 rotations; blue) and in the noise-only copy half a period later (gray), with the LOTAAS rotations measured in the same way (flat-fielded data; red) and the LoTSS energies with noise added to reach the LOTAAS S/N (dashed; mean of 300 realizations). Only 20 LoTSS rotations fall below zero, so at most 5.5\% are nulls (95\% confidence); the LOTAAS rotations near zero are mostly weak pulses.}
\label{fig:sp}
\end{figure*}

Figure~\ref{fig:sp} shows all 88 rotations in the 1 hour LOTAAS observation. The integrated profile has a full width at half maximum of $451\pm26$\,ms, or 1.1\% of the period, close to the 432 and 456\,ms reported at higher frequencies by \citet{Wang2025}, where the smearing caused by their overestimated DM is smaller than the pulse width (Section~\ref{sec:dm}). It consists of three components, which peak near $-0.10$, 0.00 and $+0.18$\,s relative to the central peak and are separated by dips to about 75\% of the peak intensity (Figure~\ref{fig:sp}a). The components persist when the 15 brightest rotations are removed, and they appear in both halves of the hour. Individual pulses consist of one to three narrow sub-pulses within this envelope. Their median width at half maximum is 7.7\,ms, with 16--84\% of them between 6 and 11\,ms (Figure~\ref{fig:sp}d). In the brightest pulses the sub-pulses are about 80\,ms apart (Figure~\ref{fig:sp}d). Of the 85 spacings between consecutive sub-pulses above $4\sigma$ in the flat-fielded copy of the data, 29 lie between 65 and 95\,ms, against 14\% for sub-pulses placed at random within the profile. Most of this signal comes from the seven brightest pulses; the other 81 rotations on their own show no significant excess of these spacings.

The dynamic spectra of the three LoTSS observations of P048+14 add 1056 rotations, 704 of them consecutive in 2017. In the full-array beam (Section~\ref{sec:lotss}) the pulse has a mean S/N of 15 per rotation, measured with a matched filter at the predicted arrival time (Appendix~\ref{app:fullarray}). In only 20 rotations does the measured pulse energy fall below zero (Figure~\ref{fig:sp}e). A null has zero mean energy, so nulls would give as many negative as positive values, while pulses at this S/N almost never fall below zero; at most 5.5\% of the rotations are therefore nulls (95\% confidence; see \citealt{Ritchings1976} and \citealt{Kaplan2018} for the general method). In the LOTAAS dynamic spectrum of the beam containing the pulsar, with a mean S/N of 6 per rotation, about 9\% of the rotations look like nulls; the LoTSS energies with noise added to the same S/N give the same fraction, so these are mostly weak pulses. The pulsar thus emits in nearly every rotation in all four observations, from 2017 to 2023, so it is not a rotating radio transient \citep{McLaughlin2006}, which \citet{Tyulbashev2025} found it to resemble. Sporadic detections at 111\,MHz are expected when only the brightest pulses exceed the detection threshold and the pulsar scintillates strongly (Section~\ref{sec:prop}). The pulse energy varies from rotation to rotation with a modulation index of 0.6--0.7, and the arrival time of the pulse within its window scatters by 100--125\,ms rms. Neither varies periodically. A periodic modulation with a period of 2 to 80 rotations and an amplitude above 35\% in energy or 65\,ms in arrival time would have been detected, so we see no drifting sub-pulses on these time scales.

\subsection{Dispersion Measure} \label{sec:dm}
\begin{figure*}[t!]
\centering
\includegraphics[width=\textwidth]{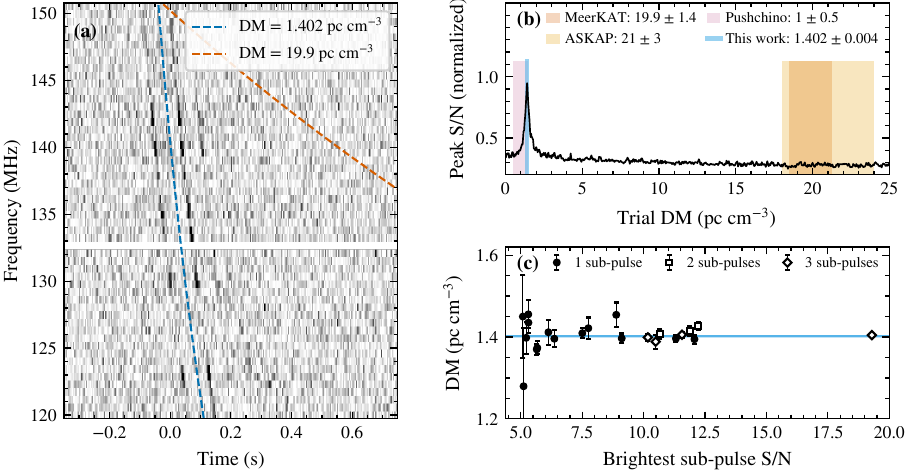}
\caption{Dispersion measure of PSR J0311+1402 from LOFAR single pulses (LOTAAS; 2017 September 15).
(a) The brightest pulse, frequency against time, without dedispersion; the dashed lines show the sweeps for DMs of 1.402 and 19.9\,pc\,cm$^{-3}$, for reference.
(b) Peak S/N against trial DM, averaged over the 11 brightest pulses after normalizing each, with the DMs (in pc\,cm$^{-3}$) reported by \citet{Wang2025} and \citet{Tyulbashev2025} and the value we report here.
(c) DM of each pulse from a fit with fitburst (Appendix~\ref{app:dm}), against the S/N of its brightest sub-pulse; the symbols give the number of sub-pulses. The band shows the adopted $1.402\pm0.004$\,pc\,cm$^{-3}$.}
\label{fig:dm}
\end{figure*}

The integrated profile has a full width at half maximum of 0.45\,s, while at a DM of 1.4\,pc\,cm$^{-3}$ the dispersive sweep across our band is 0.15\,s. The profile therefore constrains the DM only to about $\pm0.5$\,pc\,cm$^{-3}$. However, individual pulses are made of sub-pulses with a typical full width at half maximum of 8\,ms (Figure~\ref{fig:dm}a). We fitted every pulse with a sub-pulse brighter than $5\sigma$ with fitburst \citep{Fonseca2024}, run in FLITS \citep{Kuiper2026}, using one Gaussian component per sub-pulse and a single DM for all components of a pulse (Appendix~\ref{app:dm}). The 22 such pulses in the beam closest to the pulsar give $\mathrm{DM} = 1.4034 \pm 0.0029$\,pc\,cm$^{-3}$ (Figure~\ref{fig:dm}c). The flat-fielded copy of the LOTAAS dynamic spectra (Section~\ref{sec:lotaas}) gives the same value. The three neighboring LOTAAS tied-array beams see the same pulses through a different, frequency-dependent beam response; with about 11 pulses each, they give 1.392--1.411\,pc\,cm$^{-3}$. Averaging the four beams, and allowing for a scatter between beams beyond their statistical errors, we adopt $\mathrm{DM} = 1.402 \pm 0.004$\,pc\,cm$^{-3}$. This is the DM in the observatory frame; the correction to the barycenter, a fraction $v/c \approx 8\times10^{-5}$ of the DM, is negligible. Copies of the pulsar's own pulses injected at known DMs are recovered to within 0.002\,pc\,cm$^{-3}$, and the same procedure applied to LOTAAS data of PSR B1133+16 recovers its known DM to 0.1\% (Appendix~\ref{app:dm}).

This value excludes the DMs of $19.9\pm1.4$ and $21\pm3$\,pc\,cm$^{-3}$ reported from MeerKAT and ASKAP \citep{Wang2025}: at $\mathrm{DM} = 19.9$\,pc\,cm$^{-3}$ the sub-pulses are smeared over 2\,s and cannot be seen (Figure~\ref{fig:dm}a,b). At 0.5--1.7\,GHz the delay difference between DMs of 1.4 and 19.9\,pc\,cm$^{-3}$ is only 67--195\,ms, less than half the 0.45-s pulse, and the 8-ms sub-pulses that give our DM could not be used there, because the ASKAP data have 13.8-ms resolution, and interference prevented single-pulse analysis of the MeerKAT pulsar-mode data \citep{Wang2025}. In the LOTAAS band the difference is 2.0\,s, 4.5 times the pulse width. This is consistent with the $1\pm0.5$\,pc\,cm$^{-3}$ that \citet{Tyulbashev2025} measured from single pulses at 111\,MHz, over a bandwidth of 2.5\,MHz, with the Large Phased Array of the Pushchino Radio Astronomy Observatory. We therefore confirm that it has the lowest DM of any radio pulsar known at the time of writing; the previous lowest is PSR J0108$-$1431, at 1.99\,pc\,cm$^{-3}$ \citep[ATNF catalog v2.9.0;][]{Manchester2005}. The NE2001 \citep{Cordes2002}, NE2025 \citep{Ocker2026} and YMW16 \citep{Yao2017} electron-density models place the pulsar at 122, 124 and 126\,pc, respectively. These models are poorly constrained inside the Local Bubble, where the mean electron densities toward nearby pulsars with parallaxes allow 70--175\,pc (Section~\ref{sec:near}).

\subsection{Astrometry} \label{sec:astrometry}
\begin{figure*}[t!]
\centering
\includegraphics[width=\textwidth]{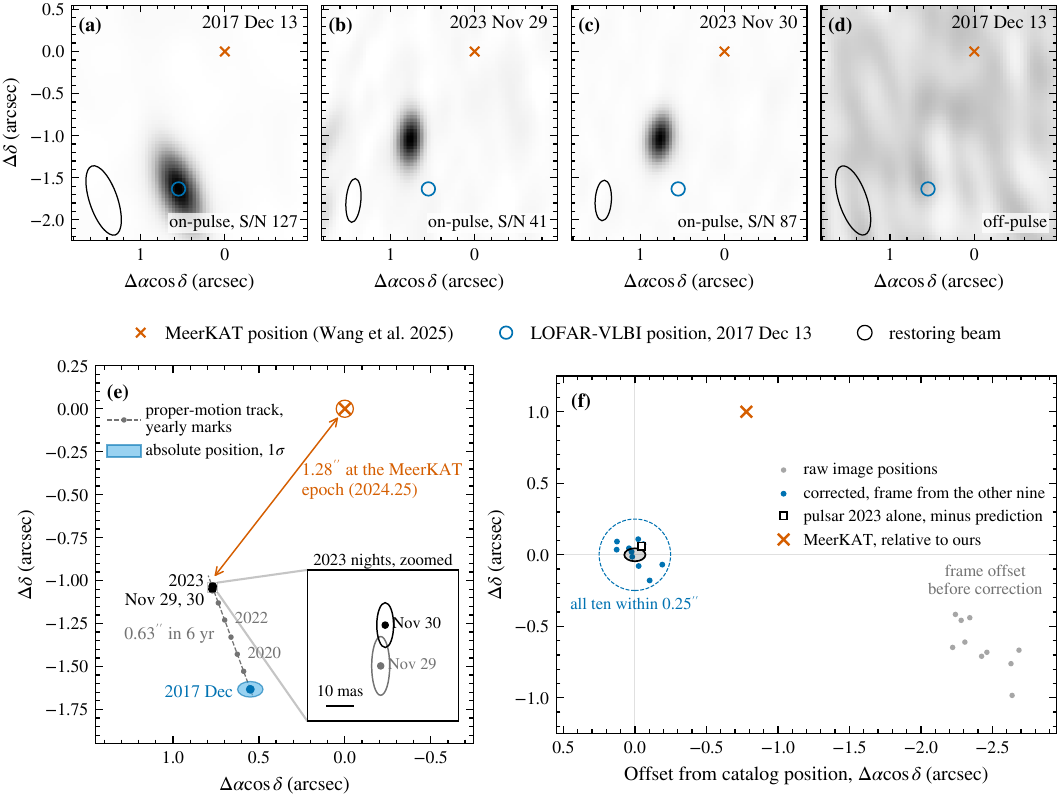}
\caption{PSR J0311+1402 with LOFAR-VLBI.
(a--c) Images made from the on-pulse integrations only (3.9\% of the data) of the three LoTSS observations, and (d) the 2017 off-pulse integrations. All images are in one absolute frame and show offsets from the MeerKAT position of \citet{Wang2025} (red cross); the blue circle marks our 2017 position and the ellipses show the restoring beams. The grayscale is linear from $-3\sigma$ to the peak in (a--c) and from $-4\sigma$ to $+12\sigma$ in (d).
(e) Fitted positions in 2017 (blue; shaded: the $1\sigma$ uncertainty of the absolute position, which shifts all epochs together) and on 2023 November 29 and 30 (black), with the proper-motion track and yearly marks. The inset zooms in on the two 2023 positions, measured a day apart from independently calibrated data (ellipses: $1\sigma$ uncertainties of the motion since 2017). At the epoch of the MeerKAT position, 2024 March--April, the pulsar was $1.28\arcsec$ from it (red circle: their quoted uncertainty).
(f) Test of the absolute frame with the ten sources with \textit{Gaia} DR3 or VLBI positions, imaged like the pulsar: their offsets from the catalog positions in the raw images (gray) and after correcting each with the frame fitted to the other nine (blue; dashed circle: $0.25\arcsec$). Also shown are the 2023 November 30 pulsar position derived from the 2023 data alone, minus the prediction from 2017 and the proper motion (square); our $1\sigma$ uncertainty (black ellipse); and the MeerKAT position relative to our position (cross).}
\label{fig:vlbi}
\end{figure*}

The pulsar is detected in every epoch, with a peak S/N of 127, 41 and 87, and is absent from the images made from the off-pulse integrations (Figure~\ref{fig:vlbi}). The restoring beams are $0.86\arcsec\times0.33\arcsec$ in 2017 and about $0.5\arcsec\times0.19\arcsec$ in 2023, and the statistical position errors are 1--2\,mas in right ascension and 3--8\,mas in declination. The positions at each epoch are measured in a frame set by the self-calibration of the in-field source. These frames differ by a few hundred mas between epochs and are tilted across the field by residual ionospheric phase gradients. For each pair of epochs we therefore took the frame shift at the pulsar to be the shift of the in-field source plus the gradient fitted to the shifts of 14--21 reference sources detected at both epochs, evaluated at the pulsar, $4.7\arcmin$ away (Appendix~\ref{app:frame}). The two 2023 observations, a day apart and calibrated independently, give a shift of the pulsar of $(-3\pm4, +15\pm13)$\,mas in right ascension and declination, consistent with zero (Figure~\ref{fig:vlbi}e, inset). From 2017 to the two 2023 observations we find $\mu_{\alpha*} = 37.0\pm0.6$ and $36.7\pm0.6$\,mas\,yr$^{-1}$ and $\mu_\delta = 97.8\pm2.0$ and $100.5\pm1.5$\,mas\,yr$^{-1}$. We adopt $\mu_{\alpha*} = 37\pm2$\,mas\,yr$^{-1}$ and $\mu_\delta = 99\pm3$\,mas\,yr$^{-1}$, with uncertainties that cover alternative choices of references and frame model and a re-imaging of all epochs with the stations and resolution they have in common (Appendix~\ref{app:frame}).

For the absolute position, we imaged 40 LoTSS sources with a \textit{Gaia} DR3 counterpart within $1\arcsec$ \citep{GaiaDR3} and the calibrators J0313+1254 and J0314+1508, whose positions are known to milliarcseconds from VLBI \citep{Petrov2025}, with the same solutions as the pulsar, and fitted a plane to their offsets from those positions. Ten of them, eight \textit{Gaia} sources and both calibrators, are detected at S/N\,$\ge6$; corrected with the plane fitted to the other nine, each lies within $0.21\arcsec$ of its catalog position (Figure~\ref{fig:vlbi}f). An independent tie, with the calibration solutions of the direction-dependent calibrators, agrees within $0.5\sigma$ (Appendix~\ref{app:frame}). On 2017 December 13 (MJD 58100) the pulsar was at $\alpha = 03^{\mathrm{h}}11^{\mathrm{m}}18\fs628(5)$, $\delta = +14\arcdeg02\arcmin18\farcs86(5)$ (ICRS). With the proper motion, this places it $0.78\arcsec$ east and $1.00\arcsec$ south of the MeerKAT imaging position of \citet{Wang2025} at its epoch, 2024 March--April: $1.3\arcsec$ away, against their quoted uncertainty of $0.05\arcsec$ (Figure~\ref{fig:vlbi}e). Positions measured in the LoTSS DR3 field images, which are tied to Pan-STARRS \citep{ShimwellDR3}, also lie 0.9--$1.5\arcsec$ south of the MeerKAT position. The 2023 November 30 observation, tied to the absolute frame independently, agrees with the 2017 position and the proper motion within $1\sigma$ (Figure~\ref{fig:vlbi}f).

The total proper motion, $106\pm3$\,mas\,yr$^{-1}$ toward position angle $20\arcdeg\pm1\arcdeg$ (east of north; Figure~\ref{fig:vlbi}e), corresponds to a transverse velocity of 62\,km\,s$^{-1}$ at the NE2025 distance of 124\,pc, low compared with most pulsars \citep{Hobbs2005}. All three observations took place between November 29 and December 13, at nearly the same point of the Earth's orbit, so they do not constrain the parallax, $1/d \approx 8$\,mas at 124\,pc. As the pulsar lies only $4\arcdeg$ from the ecliptic, the parallax moves it almost entirely along the ecliptic, mostly in right ascension.

\subsection{Timing} \label{sec:timing}
\begin{figure*}[t!]
\centering
\includegraphics[width=\textwidth]{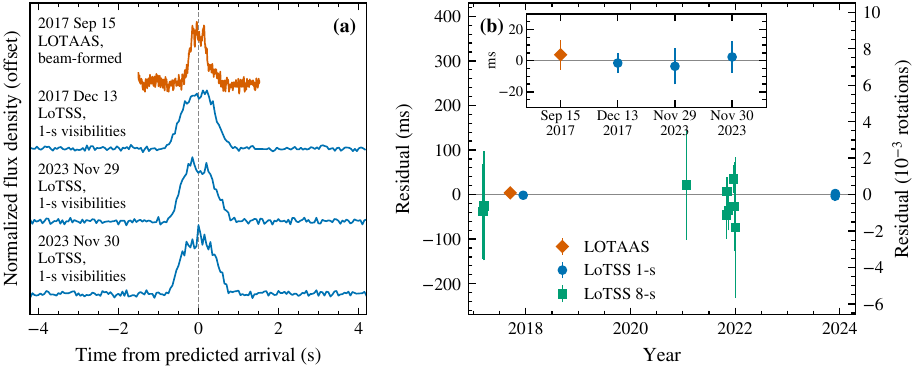}
\caption{Timing of PSR J0311+1402 with LOFAR.
(a) Folded, frequency-averaged pulse profile in the LOTAAS observation and the three 1-s LoTSS observations, against the arrival time predicted by the timing solution. The LOTAAS profile is the mean of all 88 rotations, shown at 20-ms resolution; the analyzed window is $\pm1.5$\,s. The LoTSS profiles are from 1-s visibilities, folded into 0.05-s bins, 20 times finer than the integrations that smear them.
(b) Residuals of the timing fit (phase, spin frequency and its derivative, and an offset for the 8-s arrival times) for all 13 observations, in milliseconds (left) and in thousandths of a rotation (right); the 8-s arrival times have larger uncertainties because the 8-s integrations smear the pulse. Inset: the LOTAAS and 1-s arrival times on a $\pm30$\,ms scale.}
\label{fig:timing}
\end{figure*}

The folded pulse is detected in LOTAAS and in all twelve LoTSS observations; in the three 1-s observations it has a peak S/N of 34--37 in the Dutch beam (Figure~\ref{fig:timing}a). We measured one arrival time per observation by fitting a Gaussian with the LOTAAS pulse width to the folded pulse, smeared by the integration time for the LoTSS dynamic spectra. The uncertainties are 6--12\,ms for LOTAAS and the 1-s data, and 31--160\,ms for the 8-s data, whose integrations are longer than the pulse.

We fitted the 13 arrival times, which span 6.7\,yr from 2017 March to 2023 November, with PINT \citep{Luo2021}, using the DE440 Solar-system ephemeris \citep{Park2021}, the terrestrial time scale TT(BIPM2023) and units of Barycentric Dynamical Time (TDB). The position and proper motion were fixed at the LOFAR-VLBI values (Section~\ref{sec:astrometry}) and the DM at 1.403\,pc\,cm$^{-3}$, the value from the beam closest to the pulsar; the adopted 1.402\,pc\,cm$^{-3}$ changes the arrival times relative to each other by less than 0.1\,ms. We fitted the phase, the spin frequency and its derivative, and an offset between the 8-s and all other arrival times, whose profile templates differ; the offset is $17\pm41$\,ms. We find $P = 40.910695278(6)$\,s at MJD 59000 and $\dot{P} = (7.63\pm0.41)\times10^{-15}$, with an rms residual of 8.0\,ms ($\chi^2 = 3.5$ for 9 degrees of freedom; Figure~\ref{fig:timing}b). Adding or removing one rotation across any one of the gaps longer than 60 days, and refitting, raises $\chi^2$ above $2\times10^4$, so the rotation count needs no external information. Moving the position by 1.5\arcsec\ changes $\dot P$ by less than $0.1\sigma$.

Our $\dot P$ agrees with the $(7.871\pm0.095)\times10^{-15}$ that \citet{Tyulbashev2025} measured from ten years of single pulses at 111\,MHz ($0.6\sigma$), and their ephemeris, read in TCB units, predicts all 13 of our arrival times with only a phase offset fitted ($\chi^2 = 8.5$). Our period also agrees with the 40.9106968(2)\,s measured by \citet{Wang2025} in 2024 if their value is in units of Barycentric Coordinate Time (TCB), the default of tempo2 \citep{Edwards2006}. Converted to TDB, their period is 40.9106962(2)\,s, $0.2\sigma$ from our prediction for that epoch. The observed period derivative is the sum of the intrinsic one and an apparent contribution of the total proper motion $\mu$ at distance $d$, $\dot P_\mathrm{Shk} = \mu^2 d P/c$ \citep{Shklovskii1970}, which is $1.4\times10^{-16}$ at 124\,pc, 1.8\% of the measured value. The contribution of the Galactic acceleration, about $-10^{-18}$, is negligible.

\subsection{Faraday Rotation and Polarization} \label{sec:pol}
\begin{figure*}[t!]
\centering
\includegraphics[width=\textwidth]{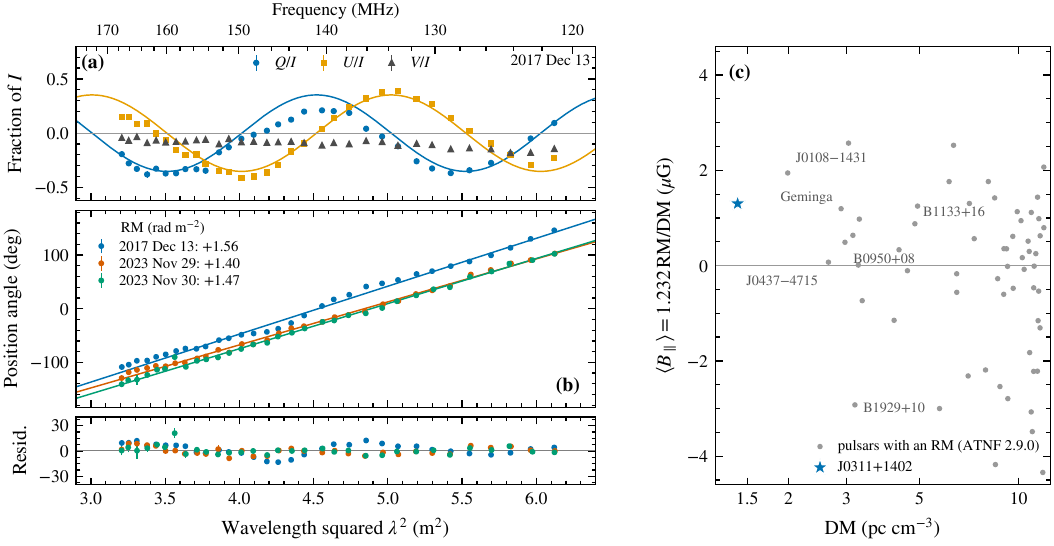}
\caption{Faraday rotation of PSR J0311+1402, after removal of the ionospheric contribution (0.47, 0.92 and 0.81\,rad\,m$^{-2}$; Section~\ref{sec:pol}).
(a) Linear polarization of the on-pulse emission in sub-bands of 1.5\,MHz on 2017 December 13 (full-array beam), as fractions $Q/I$ and $U/I$ of the total intensity, against wavelength squared. As the position angle rotates with $\lambda^2$, $Q$ and $U$ oscillate as the cosine and sine of twice that angle. The curves are $L\cos[2\,\mathrm{RM}(\lambda^2-\lambda_0^2)]$ and $L\sin[2\,\mathrm{RM}(\lambda^2-\lambda_0^2)]$ for the measured RM and $L/I = 0.35$. The axes are rotated so that the angle at the center of the band is zero, because the absolute angle is not calibrated. Gray triangles: the circular polarization, $V/I$, which stays nearly constant across the band. The ripples in $Q/I$ and $U/I$ are instrumental leakage of the pulsar's total intensity, not interference (Appendix~\ref{app:fullarray}).
(b) Position angle against wavelength squared for the three LoTSS observations, relative to each observation's angle at the center of the band. The lines have slopes equal to the RMs from RM synthesis (legend); the residuals are shown below.
(c) Mean magnetic field along the line of sight, $\langle B_\parallel\rangle = 1.232\,\mathrm{RM}/\mathrm{DM}$ in $\mu$G, against DM for the pulsars with a measured RM and a DM below 12\,pc\,cm$^{-3}$ \citep[ATNF catalog v2.9.0;][]{Manchester2005}, and for PSR J0311+1402.}
\label{fig:rm}
\end{figure*}

We measured the RM using RM synthesis \citep{Brentjens2005} on the on-pulse Stokes $Q$ and $U$ of the full-array beam. LINC had removed the ionospheric RM, 0.47, 0.92 and 0.81\,rad\,m$^{-2}$ for the three observations, computed with spinifex \citep{Mevius2025}, from the UQRG global ionospheric maps \citep{Orus2005,RomaDollase2018} and a model of the geomagnetic field, as described by \citet{SotomayorBeltran2013}. The observations give RM\,$= +1.56$, $+1.40$ and $+1.47$\,rad\,m$^{-2}$, each with a statistical uncertainty below 0.01\,rad\,m$^{-2}$. Across our band the polarization position angle rotates by about $260\arcdeg$ (Figure~\ref{fig:rm}a,b). During the 8-h observation of 2017 the RM measured in each hour varies between 1.49 and 1.64\,rad\,m$^{-2}$, and the position angle follows the RM; ionospheric models differ by up to 0.07\,rad\,m$^{-2}$ for the three observations, and LOFAR observations of bright pulsars show residual errors of this order after such corrections \citep{Porayko2019}. The spread changes little when the instrumental leakage is fitted (Appendix~\ref{app:fullarray}), so it comes mainly from errors in the ionospheric correction, and we adopt RM\,$= +1.5\pm0.1$\,rad\,m$^{-2}$. Each group of baselines on its own gives the same RM within 0.03\,rad\,m$^{-2}$, and allowing for instrumental leakage changes it by less than that (Appendix~\ref{app:fullarray}). With the DM, the mean magnetic field along the line of sight is $\langle B_\parallel\rangle = 1.232\,\mathrm{RM}/\mathrm{DM} = +1.3\pm0.1\,\mu$G, pointing toward us. PSR J0311+1402 has the lowest DM of any pulsar with a measured RM; the next is PSR J0108$-$1431, with DM\,$= 1.99$\,pc\,cm$^{-3}$ and $+1.9\,\mu$G (Figure~\ref{fig:rm}c). \citet{Wang2025} found an RM consistent with zero with MeerKAT. Across their band an RM of 1.5\,rad\,m$^{-2}$ rotates the position angle by only $8\arcdeg$, so the two results are consistent.

To measure the polarization we derotated $Q$ and $U$ of the full-array beam with the RM of each observation, and averaged them over its rotations; LINC had already removed the ionospheric part. We find that the phase-integrated linear polarization over 120--168\,MHz is 34--42\% in the three observations. Because the 1-s samples of the dynamic spectra are longer than the pulse, this is a lower limit to the polarization at full time resolution. The phase-integrated circular polarization is negative, $V/I \approx -10\%$ in 2017 and on 2023 November 29, and nearly constant across the band (Figure~\ref{fig:rm}a). On 2023 November 30, part of the linear polarization leaks into $V$, by different amounts on different baselines, which points to a calibration error affecting that observation (Appendix~\ref{app:fullarray}); there $V/I \approx -4\%$. We therefore report $V/I$ only as an indication. With MeerKAT, \citet{Wang2025} found 22--26\% linear and 4--6\% circular polarization and $90\arcdeg$ jumps of the position angle.

\subsection{Scintillation} \label{sec:prop}
\begin{figure*}[t!]
\centering
\includegraphics[width=\textwidth]{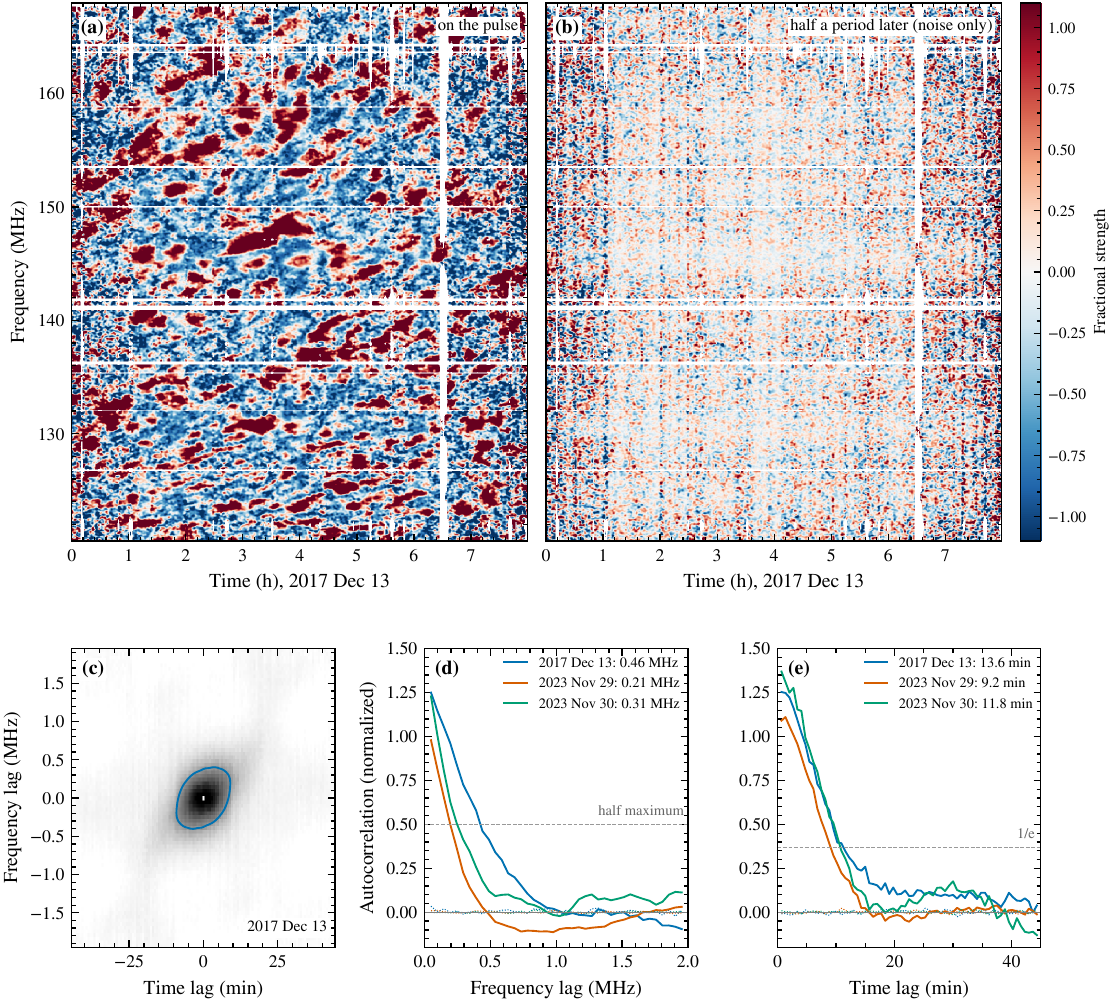}
\caption{Scintillation of PSR J0311+1402 in the LoTSS observations.
(a) The on-pulse amplitude in each rotation and 48.8-kHz channel over the full band, 120.5--168\,MHz, during the 8-h observation of 2017 December 13 (full-array beam), divided by the mean spectrum and by the band average of each rotation, and smoothed with a Gaussian of $\sigma = 1.5$ rotations (61\,s) and 1.5 channels (73\,kHz). White: weak rotations and flagged channels.
(b) The same for the noise-only copy half a period later, with the same processing and color scale.
(c) Two-dimensional autocorrelation of the data in (a), in 120.5--142\,MHz and without the zero lag; the contour is at half the maximum. Its tilt is the drift of the scintles in frequency.
(d, e) Slices through the autocorrelation along frequency lag (d) and time lag (e) for the three LoTSS observations, in 120.5--142\,MHz. Each is normalized by the amplitude of a fitted Gaussian; the legends give its half width at half maximum and 1/e time. Dotted, near zero: the same for the noise-only copies.}
\label{fig:scint}
\end{figure*}

The pulse strength varies with frequency and time in every observation (Figure~\ref{fig:scint}a for 2017). To separate the scintillation from the pulsar's own variations, we first reduced the dynamic spectrum to one amplitude per rotation and 48.8-kHz channel, with a matched filter because the 1-s samples do not resolve the pulse. We divided these amplitudes by the mean spectrum and by the band average of each rotation, computed the two-dimensional autocorrelation of the result with Fourier transforms, and fitted a two-dimensional Gaussian to it (Appendix~\ref{app:fullarray}). In the lowest third of the band, 120.5--142\,MHz (centered on 131\,MHz), the scintles have half widths at half maximum of 0.46, 0.21 and 0.31\,MHz and lifetimes (1/e) of 13.6, 9.2 and 11.8\,min in 2017 December and on 2023 November 29 and 30, respectively, and a modulation index of about 0.8 (Figure~\ref{fig:scint}c--e). The scintles extend over the whole band up to 168\,MHz (Figure~\ref{fig:scint}a); in 142--168\,MHz their half widths are 0.2--0.7\,MHz and their lifetimes 8--13\,min. We quote the values at 131\,MHz because the frequency dependence is not yet measured reliably (Appendix~\ref{app:fullarray}). LOTAAS gives 0.44\,MHz and 7.4\,min at 135\,MHz. The noise-only copy half a period later, processed in the same way, shows no such structure (Figure~\ref{fig:scint}b), and its autocorrelation remains below 0.02. The pattern is the same on the short and long Dutch baselines, whose noise, calibration and confusion are independent, and the same analysis of LOTAAS data of PSR B0950+08 reproduces its known scintillation properties \citep{Wu2022}. The scattering time, $\tau = C_1/(2\pi\nu_\mathrm{d}) = 0.4$--0.9\,$\mu$s at 131\,MHz, with $C_1 = 1.16$ for a uniform medium with a Kolmogorov spectrum \citep{Cordes1998}, is 20--40 times larger than NE2025 predicts for this line of sight. For a Kolmogorov spectrum the scintles would become as wide as the observing band near 1\,GHz, where the flux density would then vary by large factors from day to day, as \citet{Wang2025} observed with MeerKAT. Although the scintle widths and lifetimes differ between the three nights, the speed of the pattern they imply is the same, 53--57\,km\,s$^{-1}$ for a uniform medium \citep{Cordes1998}, close to the 62\,km\,s$^{-1}$ transverse velocity of the pulsar at 124\,pc (Section~\ref{sec:astrometry}). This agreement is expected wherever the scattering material lies, because the Earth's velocity is nearly the same on the three nights. How this speed changes through the year, together with a parallax, can locate the scattering material along the line of sight (Section~\ref{sec:near}).

\subsection{Limits on Thermal Emission} \label{sec:xray}
In the XRT data, in 0.3--2\,keV, where the thermal emission of an old neutron star would be detected, no photons arrived within 20\arcsec\ of the position of the pulsar at the time (Section~\ref{sec:astrometry}), against 1.06 expected from the background in a 60--180\arcsec\ annulus. The 3$\sigma$ upper limit on the source counts is then 5.9 \citep{Kraft1991}. With 72.6\% of the point-spread function inside 20\arcsec, the count rate is below $3.9\times10^{-4}$\,s$^{-1}$. The upper-limit server of the Living \textit{Swift}-XRT Point Source catalogue \citep{Evans2023} gives a consistent $3.5\times10^{-4}$\,s$^{-1}$ in 0.3--1\,keV.

To convert this into a temperature, we folded a blackbody from the whole surface through the XRT response, for an apparent radius $R_\infty = 12$--15\,km at 122--126\,pc, absorbed by $N_\mathrm{H} = 4\times10^{19}$\,cm$^{-2}$, the value expected from the DM \citep{He2013}, up to $3\times10^{20}$\,cm$^{-2}$, with the cross-sections of \citet{Morrison1983}. This gives $T_\infty < 3.2\times10^{5}$\,K ($kT_\infty < 28$\,eV) and a luminosity below $1.4\times10^{31}$\,erg\,s$^{-1}$. The XRT response falls steeply below 0.4\,keV, so the predicted count rate rises steeply with temperature, and over this range of parameters the limit varies only between 2.9 and $3.2\times10^{5}$\,K. A hot spot with $kT = 0.1$--1\,keV must have a luminosity below $(1.6$--$8)\times10^{28}$\,erg\,s$^{-1}$. The 17 UVOT snapshots, 21.1\,ks in total, give $U > 23.4$ (AB, 3$\sigma$, with the zero point of \citealt{Breeveld2011}), which constrains the temperature far less than the X-rays.

The Keck images reach 3$\sigma$ limiting magnitudes of $g = 27.4$ and $R = 27.0$ (AB), and no source is detected at this position in either filter. A galaxy 6\arcsec\ to the south does not affect the measurement, and a faint red source 1.9\arcsec\ to the west is unrelated: it lies far outside the uncertainty of the position, and thermal emission from the surface would be blue. For the blackbody parameters used for the X-rays, the $g$-band limit gives $T_\infty < 1.4\times10^5$\,K, less than half the \textit{Swift} limit, and a thermal luminosity below $4\times10^{29}$\,erg\,s$^{-1}$. It also excludes a companion brighter than $M_g = 21.9$ at 124\,pc, which rules out a white dwarf: the white-dwarf luminosity function of the solar neighborhood peaks near $M_\mathrm{bol} = 15$ and cuts off at slightly fainter magnitudes \citep{GaiaSmart2021}.

\begin{deluxetable}{lr}
\tablecaption{Properties of PSR J0311+1402 Measured with LOFAR \label{tab:params}}
\tablehead{\colhead{Parameter} & \colhead{Value}}
\startdata
Right ascension, ICRS, MJD 58100\tablenotemark{a} & 03:11:18.628(5) \\
Declination, ICRS, MJD 58100\tablenotemark{a} & $+$14:02:18.86(5) \\
Proper motion, $\mu_{\alpha*}$ (mas\,yr$^{-1}$) & $+37\pm2$ \\
Proper motion, $\mu_{\delta}$ (mas\,yr$^{-1}$) & $+99\pm3$ \\
Spin period, $P$ (s), MJD 59000 & 40.910695278(6) \\
Period derivative, $\dot{P}$ (s\,s$^{-1}$) & $(7.63\pm0.41)\times10^{-15}$\tablenotemark{b} \\
Dispersion measure, DM (pc\,cm$^{-3}$) & $1.402\pm0.004$ \\
Flux density at 144\,MHz, $S_{144}$ (mJy) & 3.2--4.6\tablenotemark{c} \\
Pulse width at half maximum, $W_{50}$ (ms) & $451\pm26$ \\
Sub-pulse width at half maximum (ms) & 7.7 (6--11)\tablenotemark{d} \\
Nulling fraction & $\leq6\%$\tablenotemark{e} \\
Linear polarization fraction, 120--168\,MHz & 34--42\%\tablenotemark{f} \\
Rotation measure, RM (rad\,m$^{-2}$) & $+1.5\pm0.1$\tablenotemark{g} \\
Scintillation bandwidth, $\nu_\mathrm{d}$ (MHz), 131\,MHz & 0.21--0.46\tablenotemark{h} \\
Scintillation time, $t_\mathrm{d}$ (min), 131\,MHz & 9--14\tablenotemark{h} \\
\enddata
\tablenotetext{a}{LOFAR-VLBI, tied to \textit{Gaia} DR3 and VLBI catalog positions (Section~\ref{sec:astrometry}). The MeerKAT imaging position of \citet{Wang2025}, $03^{\mathrm{h}}11^{\mathrm{m}}18\fs59$, $+14\arcdeg02\arcmin20\farcs49$, measured in 2024 March or April, is $1.3\arcsec$ from our position at that epoch.}
\tablenotetext{b}{From 13 arrival times, 2017 March to 2023 November (Section~\ref{sec:timing}). \citet{Wang2025} give $\dot{P} < 1.25\times10^{-14}$ from 173 days of timing; \citet{Tyulbashev2025} measure $(7.871\pm0.095)\times10^{-15}$ from ten years of single pulses at 111\,MHz.}
\tablenotetext{c}{LoTSS DR3 field images of 2017 March, 2017 December and 2021 November, on the DR3 flux scale. The LOTAAS beamformed data of 2017 September give 12\,mJy at 135\,MHz, but their flux scale, set by 24 observations of 19 pulsars with flux densities from the literature \citep{Swainston2022}, is uncertain by a factor of 1.4 for a single observation.}
\tablenotetext{d}{Median and 16--84\% range of the 33 sub-pulses fitted with fitburst.}
\tablenotetext{e}{95\% upper limit from the 1056 rotations of the three LoTSS observations (Section~\ref{sec:sp}).}
\tablenotetext{f}{Averaged over the 1-s integrations: a lower limit to the polarization at full time resolution.}
\tablenotetext{g}{After removal of the ionospheric RM; the uncertainty is set by the ionospheric correction (Section~\ref{sec:pol}).}
\tablenotetext{h}{Half width at half maximum and 1/e width of the autocorrelation in 120.5--142\,MHz, full-array beam; LOTAAS gives 0.44\,MHz and 7.4\,min at 135\,MHz.}
\end{deluxetable}

\begin{deluxetable}{lr}
\tablecaption{Derived Properties of PSR J0311+1402 and Limits on Its Thermal Emission \label{tab:derived}}
\tablehead{\colhead{Parameter} & \colhead{Value}}
\startdata
\cutinhead{Derived}
Galactic longitude, latitude (deg) & 166.80, $-36.65$ \\
Distance, NE2025 (pc) & 124 (70--175)\tablenotemark{a} \\
Transverse velocity (km\,s$^{-1}$) & 62 (35--88)\tablenotemark{a} \\
Shklovskii term, $\dot{P}_\mathrm{Shk}$ (s\,s$^{-1}$) & $1.4\times10^{-16}$ \\
Spin-down luminosity, $\dot{E}$ (erg\,s$^{-1}$) & $4.3\times10^{27}$\tablenotemark{b} \\
Surface dipole magnetic field, $B$ (G) & $1.8\times10^{13}$\tablenotemark{b} \\
Characteristic age, $P/2\dot P$ (Myr) & 87\tablenotemark{b} \\
Radio pseudo-luminosity, $S_{144}\,d^2$ (mJy\,kpc$^2$) & 0.05--0.07\tablenotemark{c} \\
Mean field along the line of sight, $\langle B_\parallel\rangle$ ($\mu$G) & $+1.3\pm0.1$\tablenotemark{d} \\
Scattering time at 131\,MHz, $\tau$ ($\mu$s) & 0.4--0.9 \\
\cutinhead{X-ray, \textit{Swift} XRT, 21\,ks (3$\sigma$ upper limits)}
Count rate, 0.3--2\,keV (s$^{-1}$) & $<3.9\times10^{-4}$\tablenotemark{e} \\
Surface temperature, $T_\infty$ (K) & $<3.2\times10^{5}$\tablenotemark{f} \\
Thermal luminosity, whole surface (erg\,s$^{-1}$) & $<1.4\times10^{31}$\tablenotemark{f} \\
Hot-spot luminosity, $kT = 0.1$--1\,keV (erg\,s$^{-1}$) & $<(1.6$--$8)\times10^{28}$\tablenotemark{f} \\
\cutinhead{Optical, Keck LRIS (3$\sigma$ upper limits)}
$g$, $R$ (AB) & $>27.4$, $>27.0$\tablenotemark{g} \\
Surface temperature, $T_\infty$ (K) & $<1.4\times10^{5}$\tablenotemark{g} \\
Thermal luminosity, whole surface (erg\,s$^{-1}$) & $<4\times10^{29}$\tablenotemark{g} \\
\enddata
\tablenotetext{a}{From the DM with NE2025 \citep{Ocker2026}. In brackets, the range allowed by the mean electron densities toward nearby pulsars with parallaxes (Section~\ref{sec:near}); the transverse velocity scales with the distance.}
\tablenotetext{b}{From the measured $\dot{P}$, corrected for the Shklovskii term, for a moment of inertia of $10^{45}$\,g\,cm$^2$.}
\tablenotetext{c}{At 124\,pc.}
\tablenotetext{d}{Directed toward us; $1.232\,\mathrm{RM}/\mathrm{DM}$.}
\tablenotetext{e}{Zero counts in 21.1\,ks, with 1.06 background counts expected.}
\tablenotetext{f}{Blackbody at 124\,pc and $N_\mathrm{H} = 0.4$--$3\times10^{20}$\,cm$^{-2}$; apparent radius 12--15\,km for the whole surface.}
\tablenotetext{g}{Depth of the images. Temperature and luminosity for the blackbody parameters of note f.}
\end{deluxetable}

\section{Discussion} \label{sec:disc}
\subsection{Distance and the Local Bubble} \label{sec:near}
At 124\,pc (NE2025), PSR J0311+1402 lies within the Local Bubble, the low-density cavity, a few hundred parsecs across, around the Sun \citep{Zucker2022}, or at its wall. The nearest radio pulsars with parallax distances, PSRs J0437$-$4715 and J2144$-$3933, are at 157\,pc \citep{Deller2008,Reardon2016} and 160\,pc \citep{Deller2009,Verbiest2012}, so PSR J0311+1402 is probably the nearest known radio pulsar. Its distance rests on the electron-density model, which is poorly constrained this close to the Sun. The ten pulsars within 500\,pc with robust parallax measurements ($>5\sigma$) and DMs below 10\,pc\,cm$^{-3}$ have mean electron densities of 0.008--0.020\,cm$^{-3}$ along their lines of sight; at these densities the DM of PSR J0311+1402 corresponds to 70--175\,pc. A trigonometric parallax, about 8\,mas at 124\,pc, would give a definitive measurement of the distance, and give the mean electron density along a new line of sight through the Local Bubble.

NE2025 predicts a scattering time 20--40 times shorter than we measure (Section~\ref{sec:prop}), so the line of sight must cross a compact region of stronger density fluctuations. Thin scattering screens are common toward nearby pulsars; some have been placed near the edge of the Local Bubble, others well inside it \citep[][and references therein]{Ocker2024,Reardon2025}. Toward PSR J0311+1402, the three-dimensional dust map of \citet{Edenhofer2024} shows dust from 105--120\,pc onwards, peaking at 130--140\,pc. The hot gas in the Bubble, at $\sim10^6$\,K, has an electron density of only about $4\times10^{-3}$\,cm$^{-3}$ \citep{Snowden2014,Yeung2024}. Even if it filled the whole path, it would contribute 0.5\,pc\,cm$^{-3}$ at 124\,pc, and 0.7\,pc\,cm$^{-3}$ at 175\,pc, to the DM of 1.4\,pc\,cm$^{-3}$, so at least half of the DM comes from denser gas. The pulsar may therefore lie at the wall of the Bubble, and much of its DM and scattering may arise close to it.

The magnetic field that \citet{Salvati2010} fitted to the RMs of four pulsars at 160--300\,pc inside the Local Bubble, 3.3\,$\mu$G, is directed within $15\arcdeg$ of our line of sight and predicts $\langle B_\parallel\rangle = +3.2\,\mu$G. The interstellar field just outside the heliosphere, 2.9\,$\mu$G \citep{Zirnstein2016}, is $31\arcdeg$ from it and predicts $+2.5\,\mu$G. We measure the same sign but 40--50\% of the strength. Either the field along this path is weaker or partly disordered, or the free electrons are concentrated where the field is weaker, for example in the wall near the pulsar rather than spread along the path.

With a parallax distance, the speed of the scintillation pattern measured through the year would locate the scattering screen along the line of sight \citep{Cordes1998}, and the DM and RM can be divided between the interior of the Local Bubble and its wall. Our LOFAR-VLBI observations, all taken within two weeks of the year, cannot measure the parallax (Section~\ref{sec:astrometry}).

\subsection{Beyond the Death Line} \label{sec:death}
\begin{figure*}[t!]
\centering
\includegraphics[width=\textwidth]{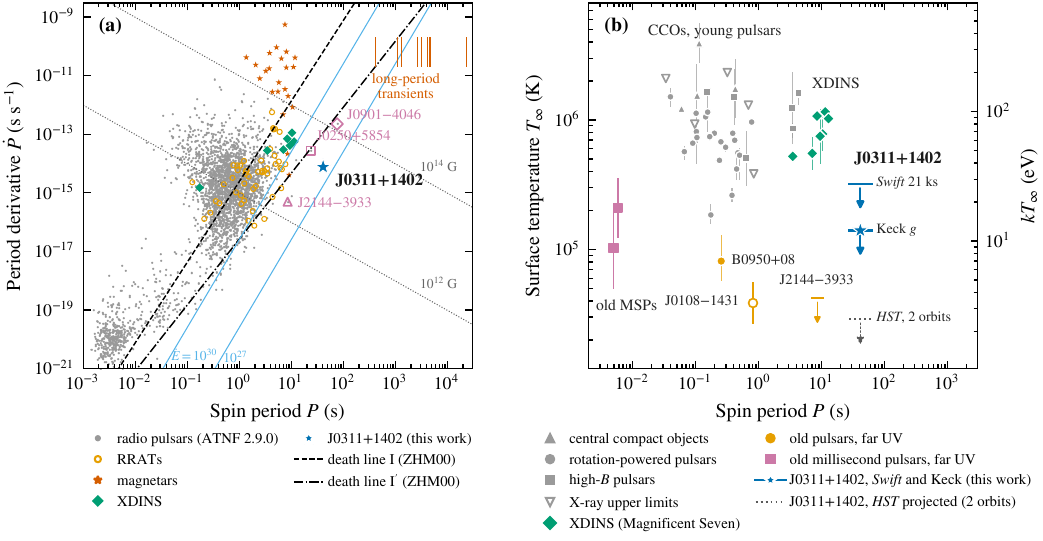}
\caption{PSR J0311+1402 in the context of the neutron-star population.
(a) Period and period derivative of the radio pulsars in the ATNF catalog v2.9.0 \citep{Manchester2005}, with the RRATs, magnetars and X-ray dim isolated neutron stars (XDINS), the slowest known radio pulsars, PSRs J0250+5854, J0901$-$4046 and J2144$-$3933, and, as ticks, the periods of the long-period transients whose nature is open, most of which have only upper limits on $\dot P$ \citep{Hyman2005,HurleyWalker2022,HurleyWalker2023,Caleb2024,Dobie2024,McSweeney2025,Dong2025a,Lee2025,WangZ2025}; white-dwarf binaries \citep[see][]{Rea2026,Mo2026} and CHIME/ILT J1634+44, which spins up \citep{Dong2025b}, are left out. Dashed and dash-dotted: death lines I and I$'$ of \citet{Zhang2000}; dotted: surface dipole fields of $10^{12}$ and $10^{14}$\,G; blue: spin-down luminosities of $10^{27}$ and $10^{30}$\,erg\,s$^{-1}$.
(b) Surface temperature against spin period for neutron stars with thermal emission \citep{Potekhin2020} and old pulsars and millisecond pulsars observed in the far UV: PSRs B0950+08 \citep{Pavlov2017,Abramkin2022}, J0108$-$1431 (a tentative detection, open symbol; \citealt{Abramkin2021}), J2144$-$3933 (upper limit; \citealt{Guillot2019}), J0437$-$4715 \citep{Durant2012} and J2124$-$3358 \citep{Rangelov2017}. For PSR J0311+1402 we show the \textit{Swift} and Keck limits and the limit that two orbits of \textit{HST} imaging in the far UV could reach, scaled from the observation of PSR J2144$-$3933 \citep{Guillot2019}.}
\label{fig:context}
\end{figure*}

With $\dot E = 4.3\times10^{27}$\,erg\,s$^{-1}$, PSR J0311+1402 has the lowest spin-down luminosity of any known radio pulsar, 4.7 times below that of PSR J0901$-$4046, and it lies beyond the death lines of \citeauthor{Zhang2000} (\citeyear{Zhang2000}; Figure~\ref{fig:context}a). Where such lines lie depends on the assumed geometry of the surface magnetic field, and over the plausible range of geometries they spread into a `death valley' \citep{Chen1993}. Yet nothing in its emission suggests that it is switching off. It nulls in at most 6\% of rotations, whereas old pulsars tend to null more \citep{Wang2007}. Its pulse energy varies with a modulation index of 0.6--0.7, it is 34--42\% linearly polarized at 150\,MHz, with orthogonal-mode jumps at 1.3\,GHz \citep{Wang2025}, and the sub-pulses of its brightest pulses are about 80\,ms apart, twice the $10^{-3}P$ that \citet{Kramer2024} found across radio-emitting neutron stars. We see no drifting sub-pulses with $P_3$ below 80 rotations, but the relation between $P_3$ and $\dot E$ of \citet{Basu2016} predicts several hundred rotations at this $\dot E$, beyond what our data can test.

Our X-ray and optical limits place PSR J0311+1402 well below the X-ray dim isolated neutron stars, which have similar dipole fields, (1--3)$\times10^{13}$\,G, but are much younger and have surface temperatures of (0.5--1.2)$\times10^6$\,K \citep{Potekhin2020}; at 124\,pc, even the coolest of them would have given about 100 counts in our \textit{Swift} exposure (Figure~\ref{fig:context}b). Our limit of $1.4\times10^5$\,K does not yet test whether PSR J0311+1402 is heated: without heating, a neutron star would have cooled to about $10^3$\,K by its characteristic age \citep{Yakovlev2004}, and the old non-recycled pulsars measured in the far UV are all colder than our limit. PSR B0950+08 is at about $10^5$\,K \citep{Pavlov2017,Abramkin2022}, PSR J0108$-$1431 at (3--6)$\times10^4$\,K if its tentative detection is thermal \citep{Abramkin2021}, and PSR J2144$-$3933 below $4\times10^4$\,K \citep{Guillot2019}. The millisecond pulsars in Figure~\ref{fig:context}b are warmer, (0.5--3.5)$\times10^5$\,K \citep{Durant2012,Rangelov2017}, but their spin-down power is about a million times that of PSR J0311+1402, enough to keep them this warm through rotochemical heating or vortex creep \citep{Gonzalez2010}. PSR J2144$-$3933 is the only other radio pulsar slower than 5\,s within 300\,pc. It rotates five times faster and has a six times higher spin-down luminosity, but it loses angular velocity at nearly the same rate, with $\dot\Omega$ within 20\%, and its inferred dipole field is ten times weaker. Heating driven by the spin-down, such as vortex creep or rotochemical heating \citep[see][]{Guillot2019}, would make PSR J0311+1402 no warmer than PSR J2144$-$3933, while heating by the decay of its stronger field could make it warmer. At these temperatures the thermal spectrum peaks near 0.1\,$\mu$m and almost no flux reaches the X-ray band, so the far UV is the most sensitive band: two orbits of \textit{HST} imaging would reach about $3\times10^4$\,K for PSR J0311+1402, below the limit for PSR J2144$-$3933, and could show whether it is the warmer of the two.

Spin-down by a disk of supernova fallback material can produce periods of tens of seconds \citep{Ronchi2022}, and could have brought PSR J0901$-$4046 to a period of 76\,s in less than $10^6$\,yr \citep{Gencali2023}, so the long period of PSR J0311+1402 does not by itself show that it is old. A disk that allows radio emission must lie outside the light cylinder, $2\times10^{11}$\,cm from the star, where a surface colder than $1.4\times10^5$\,K heats it to at most a few hundred kelvin. Such a disk would emit in the mid-infrared, so our optical limits do not constrain it. If a disk supplies the spin-down torque, the characteristic age, $P/2\dot P = 87$\,Myr, and the dipole field inferred from $\dot P$ both overestimate the true values, and the comparison with PSR J2144$-$3933 would change.

\subsection{Why Such Pulsars Are Missed, and How Many There May Be} \label{sec:missed}
PSR J0311+1402 was missed because its signal looks undispersed. What matters for a search is the dispersive sweep across the band compared with the pulse width, not the DM itself. Across 119--151\,MHz the sweep is 0.15\,s, a third of the 0.45-s pulse; for PSR B0950+08, at DM 3\,pc\,cm$^{-3}$, it is 0.33\,s against a 9-ms pulse. At 300--400\,MHz the sweep of PSR J0311+1402 is 28\,ms, 6\% of its pulse width. Searches that remove the zero-DM signal or skip the lowest DMs to suppress interference can therefore remove this pulsar too. In our reprocessing of LOTAAS it was found without the zero-DM filter, but then set aside by the candidate selection; with the filter it is not found at all. The long period adds to the difficulty: a one-hour pointing contains only 88 rotations, and red noise reduces the sensitivity of Fourier searches at long periods. A fast-folding algorithm \citep{Staelin1969,Morello2020} suits such periods better. The one we have since added to our reprocessing detects the pulsar in the same LOTAAS beam at S/N 49.

\begin{figure}[t!]
\centering
\includegraphics[width=0.5\textwidth]{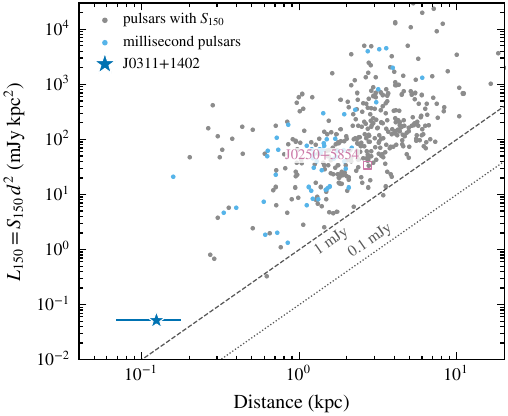}
\caption{Pseudo-luminosity at 150\,MHz, $L_{150} = S_{150}\,d^2$, against distance for the 398 pulsars with a 150\,MHz flux density in the ATNF catalog v2.9.0 \citep{Manchester2005}, mostly from \citet{Sanidas2019} and \citet{Bilous2016}, with distances from parallaxes or independent estimates where available and otherwise from the DM with NE2025. Lines: constant flux densities of 1 and 0.1\,mJy. PSR J0311+1402 (star) is at 124\,pc; the bar spans 70--175\,pc, the range allowed by the mean electron densities toward nearby pulsars with parallaxes (Section~\ref{sec:near}).}
\label{fig:lum}
\end{figure}

If its distance is correct, PSR J0311+1402 is the least luminous radio pulsar known. Its pseudo-luminosity at 150\,MHz, $S d^2 \approx 0.05$\,mJy\,kpc$^2$, is about seven times below that of the faintest of the 398 pulsars with 150\,MHz flux densities in the ATNF catalog \citep{Manchester2005}, most of them from LOTAAS \citep{Sanidas2019} and the LOFAR census of \citet{Bilous2016}, and 2000 times below their median, with distances from parallaxes where available and otherwise from NE2025 (Figure~\ref{fig:lum}). Pseudo-luminosities compare mean flux densities, but at the same mean flux density a narrower pulse is easier to detect: the S/N of a search scales as $S\sqrt{(1-\delta)/\delta}$ for a duty cycle $\delta$ \citep{Dewey1985}. Weighted this way, with the measured pulse widths, PSR J0311+1402 is still six times below the faintest. Its 1.1\% duty cycle is about twice that typical at its period, though within the scatter: the duty cycles of the 2448 normal pulsars with measured pulse widths in the ATNF catalog decrease as $P^{-0.37}$, with a scatter of 0.34\,dex, which predicts 0.55\% at 41\,s. With the predicted duty cycles for all pulsars, its weighted pseudo-luminosity is still three times below the faintest. For its spin-down luminosity, the lowest of any radio pulsar (Section~\ref{sec:death}), its radio output is not unusual: with the flux densities of 0.05--0.19\,mJy at 1284\,MHz measured with MeerKAT on two days \citep{Wang2025}, $S_{1400}\,d^2/\dot E$ is (1.3--5.3)$\times10^{-31}$\,mJy\,kpc$^2$\,erg$^{-1}$\,s, close to the $6.5\times10^{-31}$ and $3.6\times10^{-31}$ of PSRs J2144$-$3933 and J0250+5854.

Pulsars like PSR J0311+1402 can therefore only be detected within a few hundred parsecs, and only when their beam sweeps across the Earth. Its 1.1\% duty cycle is wider than those of PSRs J0250+5854, J0901$-$4046 and J2251$-$3711 (0.33--0.66\%), but it still implies a beam radius of only 1--$2\arcdeg$, and such a beam sweeps a few percent of the sky \citep{Rankin1993,Tauris1998}. If PSR J0311+1402 is typical, finding one within about 0.25\,kpc in the northern sky covered by LOTAAS implies a local density of order $10^3$\,kpc$^{-3}$, uncertain by more than an order of magnitude, and of order $10^5$--$10^6$ such pulsars in the Galaxy, comparable to the number of potentially observable ordinary radio pulsars \citep{FaucherGiguere2006}. Narrow beams may also be why deep searches have found no radio pulsations from the X-ray dim isolated neutron stars \citep{Kondratiev2009}, which have similar dipole fields and periods of 3--13\,s but are much hotter (Section~\ref{sec:death}).

\section{Conclusion}
PSR J0311+1402 has the lowest DM of any known radio pulsar, $1.402\pm0.004$\,pc\,cm$^{-3}$, and at an estimated 124\,pc it is probably the nearest. Archival LOFAR data alone give its DM, position, proper motion, period derivative, rotation measure and scintillation. It has the lowest spin-down luminosity of any radio pulsar and lies beyond the death lines, but it emits in nearly every rotation, and at 124\,pc its surface is colder than $1.4\times10^5$\,K. A parallax would fix its distance and luminosity; with it, scintillation measured through the year can place the scattering material inside the Local Bubble or at its wall; and far-UV imaging would reach about $3\times10^4$\,K and test heating late in a neutron star's life. That such a nearby pulsar was missed because its signal looks undispersed suggests that searches that keep the lowest DMs, especially at low frequencies, may find more.


\section*{Data availability}
All LOFAR data used here are public in the LOFAR Long Term Archive (\url{https://lta.lofar.eu}): the LOTAAS
observation L606916 (project LT5\_004) and the LoTSS observations L632227 (LC9\_015), L2030408 and L2030415
(LC20\_026), with their calibrator observations. The \textit{Swift} observations (target ID 03000027) are available from the
HEASARC archive, the LoTSS DR3 field images from \url{https://lofar-surveys.org}, and the Keck data from the Keck Observatory Archive after the proprietary period. The pulse arrival times and timing ephemeris, the dynamic spectra, the single-pulse measurements, and the
data products and scripts that regenerate all figures are available on Zenodo \citep{Kuiper2026data}.

\begin{acknowledgments}
This paper is based on data obtained with the International LOFAR Telescope (ILT) under project codes LT5\_004, LC9\_015 and LC20\_026. LOFAR \citep{vanHaarlem2013} is the Low Frequency Array designed and constructed by ASTRON. It has observing, data processing, and data storage facilities in several countries, that are owned by various parties (each with their own funding sources), and that are collectively operated by the ILT foundation under a joint scientific policy. The ILT resources have benefited from the following recent major funding sources: CNRS-INSU, Observatoire de Paris and Universit\'e d'Orl\'eans, France; BMBF, MIWF-NRW, MPG, Germany; Science Foundation Ireland (SFI), Department of Business, Enterprise and Innovation (DBEI), Ireland; NWO, The Netherlands; The Science and Technology Facilities Council, UK; Ministry of Science and Higher Education, Poland; The Istituto Nazionale di Astrofisica (INAF), Italy.

Some of the data presented herein were obtained at Keck Observatory, which is a private 501(c)3 non-profit organization operated as a scientific partnership among the California Institute of Technology, the University of California, and the National Aeronautics and Space Administration. The Observatory was made possible by the generous financial support of the W. M. Keck Foundation. The authors wish to recognize and acknowledge the very significant cultural role and reverence that the summit of Maunakea has always had within the Native Hawaiian community. We are most fortunate to have the opportunity to conduct observations from this mountain.

This work made use of data supplied by the UK \textit{Swift} Science Data Centre at the University of Leicester, and of data from the High Energy Astrophysics Science Archive Research Center (HEASARC), a service of the Astrophysics Science Division at NASA/GSFC. This work has made use of data from the European Space Agency (ESA) mission \textit{Gaia} (\url{https://www.cosmos.esa.int/gaia}), processed by the \textit{Gaia} Data Processing and Analysis Consortium (DPAC, \url{https://www.cosmos.esa.int/web/gaia/dpac/consortium}). Funding for the DPAC has been provided by national institutions, in particular the institutions participating in the \textit{Gaia} Multilateral Agreement.

The AstroFlash research group at McGill University, University of Amsterdam, ASTRON, and JIVE is supported by: a
Canada Excellence Research Chair in Transient Astrophysics (CERC-2022-00009); an Advanced Grant from the European
Research Council (ERC) under the European Union's Horizon 2020 research and innovation programme (`EuroFlash';
Grant agreement No. 101098079); an NWO-Vici grant (`AstroFlash'; VI.C.192.045); an NSERC Discovery Grant
(RGPIN-2025-06681); an ERC Starting Grant (`EnviroFlash'; Grant agreement No. 101223057); and an NWO-Veni grant
(VI.Veni.222.295).

AR and LZ acknowledge funding from the European Research Council (ERC) through the grant `QuickBlitz' (Grant agreement No. 101170284).

AG acknowledges support from The Brinson Foundation through a Brinson Prize Fellowship grant.

This work made use of the Dutch national e-infrastructure with the support of the SURF Cooperative using grant
nos. EINF-16601 (searchlotss) and EINF-17127 (euroflash).

We thank the developers of PILOT, the LOFAR-VLBI pipeline: its extensive documentation and ready-made containers made the VLBI work much easier, and are a model for open-source research software.
\end{acknowledgments}

\begin{contribution}
The authors after DK are listed alphabetically.
DK found the pulsar in the LOTAAS reprocessing, carried out the main analysis, made the figures and wrote the manuscript.
RA-T provided LoTSS data and detected the pulsar in the 8-s LoTSS images.
RD made the first reduction of the \textit{Swift} data and the first comparison with neutron-star temperatures.
AG led the Keck observations and reduced the images.
VP set up and commissioned the EuroFlash cluster.
IP-M suggested the search for drifting sub-pulses.
SR made the first LoTSS 1-s data products of the field.
KS arranged the Keck observations.
LZ detected the pulsar in a separate LOFAR imaging pipeline.
CB, JH, ZP and AR supervised the work.
All authors read, commented and gave feedback on the manuscript.


\end{contribution}

%
\facilities{LOFAR, \textit{Swift}(XRT and UVOT), Keck:I (LRIS), \textit{Gaia}}

\software{astropy \citep{Astropy2013,Astropy2018,Astropy2022},
          NumPy \citep{Harris2020},
          SciPy \citep{Virtanen2020},
          Matplotlib \citep{Hunter2007},
          LINC \citep[\url{https://git.astron.nl/RD/LINC};][]{deGasperin2019},
          LoSoTo \citep{deGasperin2019},
          PILOT \citep[\url{https://github.com/LOFAR-VLBI/pilot};][]{Morabito2022},
          facetselfcal \citep[\url{https://github.com/rvweeren/lofar_facet_selfcal};][]{vanWeeren2021},
          DP3 \citep{vanDiepen2018},
          EveryBeam (\url{https://git.astron.nl/RD/EveryBeam}),
          python-casacore \citep{vanDiepen2015},
          WSClean \citep{Offringa2014},
          PyBDSF \citep{Mohan2015},
          spinifex (\url{https://git.astron.nl/RD/spinifex}),
          PINT \citep{Luo2021},
          FLITS \citep{Kuiper2026,Kuiper2026zenodo},
          fitburst \citep{Fonseca2024},
          mwprop (NE2025, NE2001) \citep{Ocker2026},
          PyGEDM \citep{Price2021},
          dustmaps \citep{Green2018},
          pulsar\_spectra \citep{Swainston2022},
          POTPyRI (\url{https://github.com/CIERA-Transients/POTPyRI})
          }

\section*{(on the) Use of generative AI}
I (D.K.) am still working out how to use AI tools well in research, and I expect many colleagues
are too. While we are still forming the norms, I think transparency is essential as we can only judge
such work if we know how it was done, and good practice (using AI, but also in general), mine included, grows only when
shared. For this reason, this statement is by design more elaborate than current disclosure guidelines require: which tools I
used, why, what they did, how the results were checked, and how I kept the science my own.

I used several AI coding harnesses (and their agents) throughout this work, for the analysis as well as parts of the writing,
predominantly Claude Code (Anthropic) with the Opus~5 series of models, Codex (OpenAI) with the
GPT-6 series, and Antigravity (Google) with the Gemini-4 series (2026 September--November). The agents wrote most of the
analysis, pipeline and figure plotting code. For the literature, I gave them access to the SciX (NASA ADS)
database through its API. They then searched it for papers and took the bibliography entries from it,
so that every reference is tied to its SciX record and checked against it at once.

For me, scientific ownership is the part most easily lost when letting agents write code. I wanted to be sure I understood and owned every result rather than just approving agent output. If we are not open about how we use these tools, readers might be left to wonder whose work they are reading, and trust in the
science could suffer, however sound and important the results themselves may be. I made sure to always choose
the methods, decided between the alternatives the agents set out, and the results were always checked
independently of the agents rather than just by reading their code: with injected signals, control
pulsars, two VLBI epochs one day apart, independent reductions of the data, and
the SciX records of the papers. These checks caught several plausible-looking errors: LoTSS arrival
times 90\,ms late because of interpolated dedispersion; a published period that seemed discrepant because it was in TCB rather than TDB; a first
proper motion biased by 8\,mas\,yr$^{-1}$ by a reference frame that tilts between epochs.
All were corrected before submission.

For the initial draft, I outlined each section and wrote what it should say, then used the agents
as critical reviewers to flag unsupported claims, unclear passages, and numbers that did not match
the analysis code. They suggested cuts and rewordings, which I accepted, changed, or dropped.
That pass was mainly useful for catching numerical slips early on. Since then, the authors have
heavily edited the manuscript without the use of AI tools, and the final text is quite different from that early draft.

Using coding agents also changes what is worth doing, and, to me, this is where I see their clearest gain: work
that speeds up the science without making any of its decisions. Spreading a computation over a
cluster, for example, used to cost me more time to write than it saved. For the LOFAR-VLBI
calibration, a test on a small piece of the data showed that the default set-up was limited by
memory, and the agent split the work into 1,197 small jobs that ran from a shared queue on all
our compute nodes: all three epochs took about 12\,h, against an estimated one to two days for
the longest epoch alone, and setting this up took a morning. Likewise, a second, independent route
to a result used to cost enough to skip; here the absolute VLBI position was derived in two ways,
which agree within $0.5\sigma$. Work like this speeds up the science without costing ownership,
and I think these independent checks add to it, rather than take away from it.

In my experience, the models performed best when I gave them the best context possible. Without
the context, a model will answer like a student in a closed-book exam: from memory, in general terms, and where
memory fails, with something plausible but invented (``hallucinated'').
To me this is the most significant worry with using AI, \textit{especially} for writing. However, with the right material
it works open-book: for example, a description of the hardware and what else runs on it let the agents write code for our cluster specifically rather than something generic, allowing me to fully optimize the available compute, and SciX access let them look up and check each paper instead of recalling it. Notes from both me and the agents, kept in the project, carry this context between sessions. In practice, I also had the agents always rehearse the full chain on a small subset first (which caught three failures here), and kept long runs inspectable and stoppable. The scripts are in the Zenodo release. The agents are \textit{not} authors. All authors have read this statement and take full responsibility for the content.


\appendix

\section{Dispersion Measure with fitburst} \label{app:dm}

For each rotation, we dedispersed the 3-s window around the expected pulse at a trial DM with fractional-sample shifts, which matters for sub-pulses only a few samples wide. Sub-pulses are peaks above $5\sigma$ in the band-summed time series, within 0.6\,s of the expected arrival and at least 12\,ms apart. We fitted each pulse with fitburst \citep{Fonseca2024} in FLITS \citep{Kuiper2026}, with one Gaussian component per sub-pulse (arrival time, width, amplitude and a power-law spectrum with running) and one DM offset shared by all components, without scattering. The per-pulse DMs are averaged with inverse-variance weights, and the error is scaled by the scatter between pulses. The trial DM is then set to the result, until it changes by less than $2\times10^{-4}$\,pc\,cm$^{-3}$. Starting from 1.20, 1.41 or 1.65\,pc\,cm$^{-3}$ gives the same $1.4034\pm0.0029$\,pc\,cm$^{-3}$, from 22 pulses; one pulse with three faint sub-pulses did not converge.

A fit window margin of 20 or 60\,ms, a detection threshold of 4.5 or $6\sigma$, averaging into 27 sub-bands, or a free amplitude per sub-band instead of the power law gives DMs between 1.4026 and 1.4048\,pc\,cm$^{-3}$. The lower and upper halves of the band give $1.399\pm0.005$ and $1.420\pm0.010$\,pc\,cm$^{-3}$. The flat-fielded copy of the data gives $1.4024\pm0.0030$\,pc\,cm$^{-3}$, and beams 34, 35 and 52 give $1.392\pm0.004$, $1.403\pm0.005$ and $1.411\pm0.003$\,pc\,cm$^{-3}$; for the same pulses they differ from beam 53 by $-0.013$, $-0.004$ and $+0.007$\,pc\,cm$^{-3}$. The four beams scatter more than their errors allow ($\chi^2 = 12.6$ for 3 degrees of freedom). Adding 0.0067\,pc\,cm$^{-3}$ in quadrature to the error of each beam makes them consistent, and their weighted mean is the adopted $1.402\pm0.004$\,pc\,cm$^{-3}$.

To test for bias, we injected fitburst models of the 22 fitted pulses, dispersed at known DMs, into rotations without detectable emission and ran the full procedure from a starting DM of 1.41\,pc\,cm$^{-3}$, 12 times for each DM. Injected DMs of 1.30, 1.40 and 1.50\,pc\,cm$^{-3}$ are recovered as 1.3000, 1.4015 and 1.5010\,pc\,cm$^{-3}$, with a scatter between trials of 0.003\,pc\,cm$^{-3}$, close to the quoted statistical uncertainty. Applied to the 150 brightest pulses of PSR B1133+16 in LOTAAS data of 2017 January, the same procedure gives $4.8455\pm0.0004$\,pc\,cm$^{-3}$ from starting values of 4.79, 4.84 and 4.89\,pc\,cm$^{-3}$, 0.1\% above the LOFAR value of $4.8407\pm0.0004$\,pc\,cm$^{-3}$ measured three years earlier \citep{Bilous2016}. An error in the frequency scale would therefore change our DM by at most 0.0014\,pc\,cm$^{-3}$. Adding this and the largest bias in the injection test (0.0015\,pc\,cm$^{-3}$) in quadrature leaves the adopted uncertainty at 0.004\,pc\,cm$^{-3}$.

\section{Astrometric Reference Frame} \label{app:frame}
\begin{figure*}[t!]
\centering
\includegraphics[width=\textwidth]{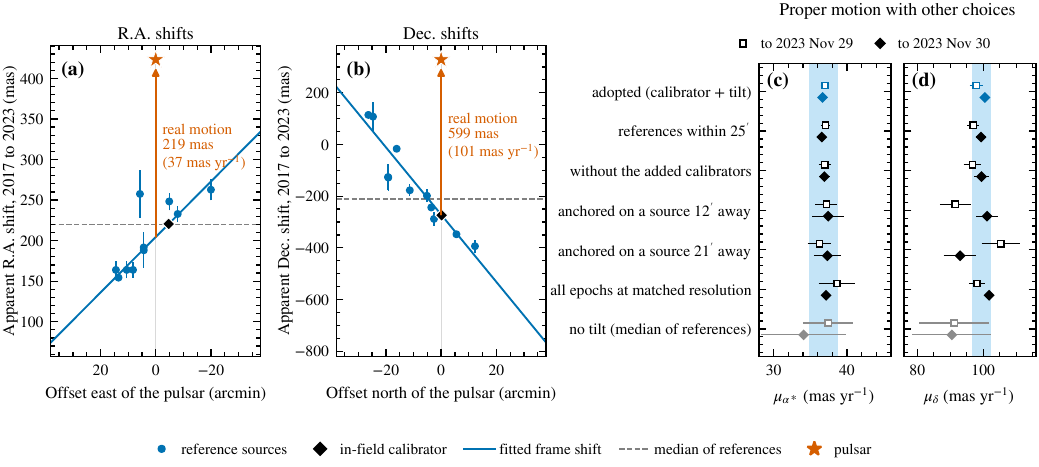}
\caption{How the proper motion is separated from the shift of the reference frame between 2017 December 13 and 2023 November 30.
(a, b) Apparent shifts in right ascension and declination of the reference sources (blue), distant sources that do not move, against their offset east or north of the pulsar; each is moved to the pulsar's declination (a) or right ascension (b) with the fitted gradient along the other axis. Resolved sources and outliers, left out of the fit, are not shown. The references follow the fitted frame shift (line), anchored on the in-field calibrator (diamond). At the pulsar's position the line gives the frame shift there, and the pulsar's apparent shift (star) lies above it by its real motion (arrow). The median of the references (dashed) misses the frame shift at the pulsar, because most references lie to one side of it.
(c, d) Proper motion with other choices of reference sources, frame anchor and resolution, for both 6-yr baselines; the shaded band is the adopted value. Without the tilt (bottom row), the proper motion in declination comes out about 8\,mas\,yr$^{-1}$ too low.}
\label{fig:frame}
\end{figure*}

The positions at each epoch are relative to the frame set by the self-calibration model of the in-field source. Between 2017 and 2023 the shifts of the reference sources change smoothly across the field, the declination shift by 11--13\,mas\,arcmin$^{-1}$ from south to north (Figure~\ref{fig:frame}b), as expected from ionospheric phase gradients that solutions toward one direction do not remove elsewhere. Because most references lie south of the pulsar, the median of their shifts misrepresents the frame at the pulsar and gives a declination proper motion about 8\,mas\,yr$^{-1}$ too low (Figure~\ref{fig:frame}c,d).

We therefore fitted, for each pair of epochs and each coordinate, a plane $a + bx + cy$ to the shifts of the references as a function of their offsets $(x, y)$ from the pulsar. Each reference is weighted by $1/(\sigma^2 + s^2)$, where $\sigma$ is its statistical error and $s \ge 10$\,mas an excess scatter that makes the reduced $\chi^2$ equal to one. References that PyBDSF splits into more than three components were left out, and outliers were removed by iterative $3\sigma$ clipping. The references include 19 of the direction-dependent calibrators within $40\arcmin$ of the pulsar, imaged with the in-field solutions. The in-field source is held at its model position by the self-calibration, so its own shift gives the frame shift at its position to about 1\,mas. The frame shift at the pulsar is this plus the fitted gradient over the $4.7\arcmin$ between them; its uncertainty follows from that of the gradient. Leaving out each reference in turn gives an rms scatter of 0.4--0.8\,mas\,yr$^{-1}$ in $\mu_{\alpha*}$ and 1.7--1.9\,mas\,yr$^{-1}$ in $\mu_\delta$. Using only references within $25\arcmin$, leaving out the added calibrators, anchoring the frame on one of two other compact sources $12\arcmin$ and $21\arcmin$ from the pulsar, or re-imaging all epochs with the 67 stations they have in common, baselines shorter than $10^6$ wavelengths and a common restoring beam of $0.95\arcsec\times0.40\arcsec$, all give proper motions consistent with the adopted values (Figure~\ref{fig:frame}c,d). A partly resolved source $7\arcmin$ from the pulsar does not work as the anchor: its fitted position moves with the resolution, and the two 2023 observations then disagree.

For the absolute frame, the direct tie uses the 8 \textit{Gaia} sources and both VLBI calibrators detected at S/N $\ge6$ in 2017 with the in-field solutions, up to $1.8\arcdeg$ from the pulsar. \textit{Gaia} positions were propagated to the epoch with their proper motions. The two-step tie fits a plane to 49 measurements of 19 anchors, each imaged with the solutions of its three nearest direction-dependent calibrators, which gives the frame of those calibrators at the pulsar. It then adds the offset between that frame and the in-field source's frame, measured by imaging the 16 calibrators within $40\arcmin$ with both their own and the in-field solutions. The two ties place the pulsar at $(+568\pm57, -1642\pm40)$ and $(+532\pm55, -1623\pm17)$\,mas from the MeerKAT position in 2017. We adopt their mean, with an uncertainty that includes the spread between variants of the tie: $(+550\pm74, -1633\pm45)$\,mas. Too few anchors are detected in the 2-hour observations of 2023 for a direct tie. The two-step tie for 2023 November 30 gives $(+723\pm18, -980\pm57)$\,mas, against $(+770, -1039)$\,mas predicted from 2017 and the proper motion.

\section{Full-Array Beam, Single Pulses, Polarization and Scintillation} \label{app:fullarray}
For each 256-s slice of each observation we ran DP3 with these steps: a phase shift to the pulsar's position in the calibrated frame of that epoch (from the on-pulse images of Section~\ref{sec:vlbi}), averaging to 48.8\,kHz, the station beam model toward the delay calibrator, the delay-calibration solutions (full Jones), the beam model toward the pulsar, and the phase and amplitude solutions of the in-field calibrator. Channels without in-field solutions were dropped, which leaves 120--168\,MHz and a few channels up to 186\,MHz. A Python step summed, for every integration and channel, the visibilities of each group of baselines (core--core, core--remote, remote--remote, international--Dutch and international--international) with the data weights. With the casacore convention $XX = I + Q$ and $XY = U + iV$ for linear feeds, Stokes $I$, $Q$, $U$ and $V$ are $\mathrm{Re}(XX+YY)/2$, $\mathrm{Re}(XX-YY)/2$, $\mathrm{Re}(XY+YX)/2$ and $\mathrm{Im}(XY-YX)/2$. Only these sums are written. The groups are combined channel by channel with weights proportional to the pulsar's amplitude divided by the noise variance.

Each channel was detrended with a 31-s running median, and channels with less than 90\% valid data or a noise level above five times the median were dropped. Sample times were moved to the barycenter and labeled with the pulse phase of the timing solution, each channel with its own dispersion delay. The pulse energy of a rotation is the amplitude of a matched filter at the predicted arrival time, with a 0.452-s Gaussian smeared over the 1-s integration as template. The same filter half a period later gives a noise-only copy, from which we take the noise. The arrival time of each rotation's pulse is the shift of the filter, in 10-ms steps within $\pm0.45$\,s, that maximizes the S/N. Because the integration is longer than the pulse, the fitted arrival time depends on where the pulse falls within its 1-s sample, by up to $\pm180$\,ms. The topocentric period is close to 40.86 integrations, so this pattern repeats every 7.0 rotations and produces a spurious peak at 0.142 cycles per rotation in the fluctuation spectra. We removed it by fitting the arrival times and energies of each observation with a two-harmonic Fourier series in the sampling phase.

For the nulling fraction we counted the rotations with negative energy. A null gives a negative energy half of the time, and an emitting rotation almost never does at a mean S/N of 15, so twice the number of negative rotations is an upper limit on the number of nulls. With 20 negative rotations, the 95\% Poisson upper limit on their expected number is 29, so at most 58 rotations, 5.5\% of 1056, are nulls. A mixture of nulls and a log-normal distribution of pulse energies does not describe the data: there are more weak pulses than the log-normal predicts, and the model then counts them as nulls. For the limits on periodic modulation we added sinusoids to the 704 consecutive energies and arrival times of 2017 and counted one as detected when its power in the fluctuation spectrum, divided by the running median of the spectrum, exceeded the highest peak of the measured spectrum. The amplitudes detected in 95\% of the trials are 21--34\% of the mean energy and 28--63\,ms for periods of 2 to 80 rotations.

For the RM we averaged the on-pulse $Q$ and $U$ over the rotations of each observation and weighted each channel by its inverse noise variance from the off-pulse copies. The resolution in Faraday depth is 1.4--1.6\,rad\,m$^{-2}$ (full width at half maximum), and the statistical uncertainty of the RM, the resolution divided by twice the S/N of the peak (73--122), is 0.004--0.007\,rad\,m$^{-2}$. LINC removes the ionospheric Faraday rotation after the beam correction. Its RMs for the line of sight to the pulsar, from the UQRG maps, are 0.43--0.53 (mean 0.47), 0.92 and 0.81\,rad\,m$^{-2}$ for the three observations; the IGS maps and the tomographic model of UPC give values within 0.07\,rad\,m$^{-2}$ of these. Had the correction the wrong sign, it would have doubled the ionospheric RM, and the three observations would differ by about 1\,rad\,m$^{-2}$ instead of 0.16. To check the sign convention of our Stokes parameters, we applied the DP3 Faraday-rotation step in its forward direction, as the ionosphere acts, to a measurement set whose data we had replaced by pure Stokes $Q$: an RM of $+0.1$\,rad\,m$^{-2}$ rotated the position angle by $+0.1\lambda^2$ in our convention. Positive RMs therefore correspond to a field pointing toward the observer. Part of the pulsar's total intensity leaks into $Q$ and $U$ in the instrument, before the ionospheric correction, and therefore appears at a Faraday depth of minus the ionospheric RM. In 2017 this leakage is 10\% of Stokes $I$, and its beating with the pulsar's polarized signal, 2\,rad\,m$^{-2}$ away, causes the ripples in Figure~\ref{fig:rm}a,b; adding it to the fit lowers the reduced $\chi^2$ from 1.9 to 1.3, while a component at plus the ionospheric RM does not. It is a fixed fraction of the pulse brightness (10--12\% of $I$ for the faintest, middle and brightest thirds of the rotations), it is equally strong on the international baselines, where local interference decorrelates, and its angle turns with the parallactic angle, so that it is fixed in the frame of the station dipoles. It is therefore leakage of the pulsar's own signal in the station beams, not polarized interference. It is largest before the pulsar transits (20--26\% of $I$) and smaller afterwards (5--10\%). In 2023 it is 4--6\% and not clearly separated. The noise-only copies show no such signal (below 0.5\%). Stokes $V$ does not follow these ripples: in 2017 and on 2023 November 29 at most 4\% of the linear polarization leaks into $V$. On 2023 November 30, 40\% does, with amounts that differ between groups of baselines, as expected for a phase error between the two dipole polarizations in the calibration of that observation; its RM nevertheless agrees with those of the other two. Fitting the polarization together with leakage terms at Faraday depths of zero and minus the ionospheric RM changes the RM by less than 0.03\,rad\,m$^{-2}$, with leakage of at most 2.5\% of Stokes $I$ at zero depth. Each group of baselines on its own gives the same RM within 0.03\,rad\,m$^{-2}$.

For the scintillation we divided the on-pulse amplitude of each rotation and channel by the mean spectrum, smoothed over 3\,MHz, and by the band average of that rotation, and weighted each value by the square of its expected S/N. We computed the two-dimensional autocorrelation of the result with zero-padded Fourier transforms that ignore masked values and fitted it with a tilted two-dimensional Gaussian, which gives the scintle bandwidth (half width at half maximum in frequency), the scintillation time (1/e width in time), the drift and the modulation index. The LoTSS values in Section~\ref{sec:prop} and Table~\ref{tab:params} are from the full-array beam in 120.5--142\,MHz. Fits in 142--155 and 155--168\,MHz give half widths 1.1--1.6 times those at 131\,MHz in 2017 and 0.9--1.2 times in 2023, where a Kolmogorov spectrum predicts 1.7 and 2.5 times. The same analysis of LOTAAS data of PSR B0950+08 also shows too weak a frequency dependence, so we do not quote a scaling index. The patterns on the short and long Dutch baselines correlate with coefficients of 0.74--0.93, equal to their autocorrelations, and the off-pulse copies show no structure. LOTAAS data of PSR B0950+08 analyzed in the same way give 0.58\,MHz and 18\,min at 135\,MHz, as expected from \citet{Wu2022}, and PSR B1133+16, whose scintles are far narrower than our channels, shows no structure.

\bibliography{references}{}
\bibliographystyle{aasjournalv7}



\end{document}